\documentclass[12pt]{article}
\usepackage[T1]{fontenc}
\usepackage{lmodern} 
\usepackage[letterpaper,margin=1in]{geometry}
\usepackage{amsmath,amssymb,amsthm,mathtools,bm}
\usepackage{commath} 
\usepackage{mleftright} 
\mleftright 
\usepackage{graphicx}
\usepackage{setspace}
\usepackage[shortlabels]{enumitem}
\setlist[enumerate]{label=\arabic*.,ref=\textup{\arabic*},font=\upshape}
\usepackage[round]{natbib}
\usepackage{xcolor}
\usepackage[colorlinks=true,linkcolor={magenta!80!black},citecolor={blue!70!black},urlcolor={blue!70!black},pagebackref]{hyperref}
\renewcommand*{\backref}[1]{}

\newcommand{\R}{\mathbb R}

\newcommand{\cP}{{\boldsymbol{\mathcal P}}}
\newcommand{\cA}{\mathcal A}
\newcommand{\cJ}{\mathcal J}
\newcommand{\cK}{\mathcal K}
\newcommand{\cS}{\mathcal S}
\newcommand{\cX}{\mathcal X}
\newcommand{\cC}{\mathcal C}

\newcommand{\cF}{\mathcal F}
\newcommand{\cQ}{\mathcal Q}
\newcommand{\bv}{{\mathbf v}}\newcommand{\bt}{{\mathbf t}}\newcommand{\bu}{{\mathbf u}}
\newcommand{\bh}{{\mathbf h}}\newcommand{\by}{{\mathbf y}}\newcommand{\bq}{{\mathbf q}}
\newcommand{\bx}{{\mathbf x}}\newcommand{\bX}{{\mathbf X}}\newcommand{\bz}{{\mathbf z}}
\newcommand{\bd}{{\mathbf d}}\newcommand{\bw}{{\mathbf w}}\newcommand{\bp}{{\mathbf p}}
\newcommand{\bA}{{\mathbf A}}\newcommand{\bff}{{\mathbf f}}
\newcommand{\bzero}{{\mathbf 0}}\newcommand{\bone}{{\mathbf 1}}
\newcommand{\beps}{{\boldsymbol\varepsilon}}
\newcommand{\bxi}{{\boldsymbol\xi}}
\newcommand{\bpi}{{\boldsymbol\pi}}
\newcommand{\bmu}{{\boldsymbol\mu}}
\newcommand{\brho}{{\boldsymbol\rho}}
\newcommand{\E}{\mathrm E}
\newcommand{\Prob}{\mathrm P}
\DeclareMathOperator{\conv}{conv}

\DeclareMathOperator{\range}{range}
\DeclareMathOperator{\graph}{graph}
\DeclareMathOperator{\dom}{dom}
\DeclareMathOperator{\inte}{int}
\DeclareMathOperator{\cl}{cl}

\DeclareMathOperator*{\argmax}{argmax}
\newcommand{\Cc}{\textup{C}}
\newcommand{\Sc}{\textup{S}}
\newcommand{\Cp}{\textup{C\textsuperscript{+}}}
\newcommand{\Sp}{\textup{S\textsuperscript{+}}}

\makeatletter
\def\th@plain{\thm@notefont{}\itshape}
\def\th@definition{\thm@notefont{}\normalfont}
\makeatother

\newtheorem{theorem}{Theorem}
\newtheorem{proposition}{Proposition}
\newtheorem{corollary}{Corollary}
\newtheorem{lemma}{Lemma}
\theoremstyle{definition}
\newtheorem{definition}{Definition}
\newtheorem{example}{Example}
\numberwithin{example}{section}
\newenvironment{proofof}[1]{\par\noindent\textsc{Proof of #1.}\ }{\hfill$\square$\par}

\newenvironment{condition}[1]{\begin{list}{}{\leftmargin=2.2em\labelwidth=2em\labelsep=0.4em}\item[\textbf{(#1)}]}{\end{list}}

\title{Locally Lipschitz Demand and Inverse Demand in Additive Random Utility Models\thanks{We thank Frederik Hansen and Terry Rockafellar, as well as the participants at the 2025 SAET conference in Ischia and internal seminars at the University of California, Berkeley and the National University of Singapore for insightful comments and discussions. S{\o}rensen is grateful for research support from the Aarhus Center for Econometrics (ACE) funded by the Danish National Research Foundation grant number DNRF186.}}
\author{Frederik Brandt\textsuperscript{1}, Jesper R.-V. S{\o}rensen\textsuperscript{1,2}, and Mogens Fosgerau\textsuperscript{1}\\[4pt]
{\normalsize\textsuperscript{1}\textit{University of Copenhagen}}\\
{\normalsize\textsuperscript{2}\textit{Aarhus Center for Econometrics (ACE)}}}
\date{December 15, 2026}

\begin{document}
\maketitle

\begin{abstract}
\noindent We use convex analysis to formulate locally Lipschitz versions of the Williams--Daly--Zachary and Hotz--Miller theorems for the additive random utility model of discrete choice. We provide necessary and sufficient conditions for demand and its inverse to reduce to functions that are both locally Lipschitz continuous and locally strongly monotone. The conditions hold in workhorse models such as logit, nested logit, probit and mixed logit. Under these conditions, estimators of systematic utility based on demand inversion inherit their rates of convergence from the demand estimators on which they are based. Moreover, when demand is differentiable, demand derivatives are locally bounded, with own derivatives locally bounded away from zero, which bounds the markups implied by Bertrand--Nash pricing.
\end{abstract}

\noindent\textsf{\textbf{Keywords:}} Additive random utility model; Convex duality; Demand inversion; Discrete choice; Lipschitz continuity; Local strong convexity; Local strong monotonicity.

\noindent\textsf{\textbf{JEL classification:}} C25, C65, D11, L13.

\section{Introduction}

Additive random utility discrete choice models (ARUM) have been immensely useful for empirical economic research since the path-breaking contributions by Daniel McFadden \citep{McFadden1978,McFadden1981}. Applications of the ARUM discrete choice model have relied crucially on two fundamental theoretical results, the Williams--Daly--Zachary (WDZ) theorem for demand and the Hotz--Miller demand inversion theorem \citep{HotzMiller1993}.\footnote{The WDZ theorem is attributed to \citet{Williams1977} and \citet{DalyZachary1978}. For additional context, see also \citet{McFadden1978}, \citet[Section 5.8]{McFadden1981} and \citet[Theorem 3.1]{Rust1994}.} In this paper, we provide locally Lipschitz versions of these two theorems under conditions that are both necessary and sufficient. We illustrate their use for convergence rates of demand inversion estimators and for bounds on demand derivatives.

The literature on discrete choice and the additive random utility model is vast, dating back to at least the 1970s. \citet{SF2022} (henceforth SF) provide a summary of related earlier work on the discrete choice ARUM, which we will not repeat here. Instead, we will discuss SF in some detail as it is an immediate precursor for the present paper. Imposing no restrictions on the joint distribution of random utility components or the functional form of systematic utility components, SF provide necessary and sufficient conditions for demand and its inverse to reduce to functions rather than correspondences. Jointly, these conditions make demand a continuous function with a continuous inverse. Consequently, plug-in estimators of systematic utility based on demand inversion (also known as Hotz--Miller inversion) inherit their consistency from the choice probability estimators.

The present paper complements SF by providing necessary and sufficient conditions for demand and its inverse to reduce to functions that are not only continuous but locally Lipschitz continuous. As a consequence, estimators of systematic utility based on demand inversion inherit the rate of convergence of the underlying choice probability estimators, and plug-in estimators of choice probabilities inherit the rate of the underlying utility estimators. The conditions also yield local bounds on demand derivatives, price elasticities and the markups implied by Bertrand--Nash pricing. They hold in the workhorse specifications of industrial organization, including mixed logit with an arbitrary mixing distribution. The bounds on price elasticities and markups do not cover random coefficients on price, however, since these make the distribution of the random utility components depend on prices.

Closely related contributions connect regularity of random utility models to convex optimization and online learning. \citet*{MNS2022} construct prox-functions on the simplex from conjugate surplus functions. Their sufficient conditions yield global Lipschitz continuity of choice probabilities and global strong convexity of conjugate surplus, with explicit bounds for generalized extreme value models, including generalized nested logit. These bounds support convergence guarantees for optimization algorithms. \citet{Melo2025} uses the connection between surplus smoothness and conjugate curvature to derive regret bounds for learning in random utility models and to establish equivalence between his Social Surplus Algorithm and Follow-The-Regularized-Leader. We complement these contributions by providing necessary and sufficient conditions on switching probabilities for local regularity of both demand and inverse demand, within the general ARUM framework of SF. Our characterizations require no second derivatives and distinguish the conditions governing the two directions of the demand mapping. In particular, inverse demand can be locally Lipschitz continuous even when forward demand
remains set-valued.

We formulate the general ARUM in Section~\ref{sec:setup} and recap and recast the main conditions of the first-order theory developed in SF in Section~\ref{sec:first}. Section~\ref{sec:higher} presents conditions that characterize when the choice probability correspondence and its inverse reduce to single-valued mappings that are both locally Lipschitz continuous and locally strongly monotone, and Section~\ref{sec:relation} highlights how these results relate to the existing theory. Section~\ref{sec:applications} discusses workhorse models and applications to demand inversion and demand derivatives, and Section~\ref{sec:conclusion} concludes. Appendix~\ref{app:convex} gives a summary of definitions and results from convex analysis used throughout the paper. Appendix~\ref{app:proofs} contains proofs of our main results and supporting lemmas.

\paragraph{Notation.} Unless otherwise mentioned, vectors $\bx$ and $\by$ in a finite-dimensional Euclidean space are understood as columns. $\langle\bx,\by\rangle$ denotes their usual inner product. $\left\|\cdot\right\|$ and $\left\|\cdot\right\|_\infty$ denote the Euclidean (or $\ell_2$) and supremum (or $\ell_\infty$) norms, respectively. The interior and closure of a set $S$ are denoted $\inte S$ and $\cl S$, respectively. We write $\conv S$ for the convex hull of $S$. The cardinality of $S$ is denoted $|S|$. 
Notation from convex analysis, such as subdifferentials, convex conjugates, almost differentiability and almost strict convexity, is collected in Appendix~\ref{app:convex}.

\section{Discrete choice model setup}\label{sec:setup}

We begin by setting up a maximally general version of the additive random utility model of discrete choice. For easy reference, we reuse the bulk of the notation from SF.

\subsection{The agent's problem}\label{sec:agent}

An agent chooses among $J+1$ mutually exclusive alternatives, labeled $\{0,1,\dots,J\}=:\cJ$. The agent associates utility $\pi_j(\bX)+\varepsilon_j$ to alternative $j\in\cJ$, where $(\pi_0(\bX),\pi_1(\bX),\dots,\pi_J(\bX))$ are \emph{systematic} utility components that depend on a conditioning variable $\bX$, and where $\{\varepsilon_j\}_{j=0}^J$ are \emph{random} utility components. Both $\bX$ and $\{\varepsilon_j\}_{j=0}^J$ are random variables defined on a common probability space $(\Omega,\cF,\Prob)$. They are not assumed to be independent. $\bX$ is observable to both the agent and the researcher, while the random utility components are observed only by the agent. Our treatment of the functions $\pi_j:\cX\to\R$, $j\in\cJ$, will be nonparametric; they are only assumed to be measurable with domain $\cX$ equal to the support of $\bX$. As in SF, we initially impose no conditions on the conditional distribution of random utility. Our analysis thus differs from most of the earlier literature (see SF, Section 1.1), which assumes the conditional distribution to be absolutely continuous (with respect to the Lebesgue measure) with first moments (i.e., $\E[|\varepsilon_j|]<+\infty$ for all $j$).

The agent's problem is to \[ \text{maximize}\quad\pi_j(\bX)+\varepsilon_j\quad\text{subject to}\quad j\in\cJ. \] As we have imposed no conditions on the distribution of the random utility components, utility ties may occur with positive probability. The solution to the agent's optimization problem depends only on utility differences, so we may normalize $\pi_0(\bx)=0$ for all $\bx\in\cX$ and $\varepsilon_0\equiv0$ and treat alternative 0 as the ``outside'' (or baseline) option. To reformulate the agent's problem, let $\{\bu_j\}_{j=1}^J$ be unit vectors satisfying $u_{j,k}=1$ if $j=k$ and zero otherwise, and write $\bu_0:=\bzero$ for the origin in $\R^J$. The agent's problem may then be written as
$
\max_{j\in\cJ}\{\pi_j(\bX)+\varepsilon_j\}=\max_{j\in\cJ}\langle\bpi(\bX)+\beps,\bu_j\rangle,
$
where $\bpi(\bx):=(\pi_1(\bx),\dots,\pi_J(\bx))$ and $\beps:=(\varepsilon_1,\dots,\varepsilon_J)$ omit alternative 0. Define the \emph{argmax correspondence} $\cA:\R^J\rightrightarrows\cJ$ by
\[
\cA(\bt):=\argmax_{j\in\cJ}\langle\bt,\bu_j\rangle,
\]
so that the solution to the agent's problem is $\cA(\bpi(\bX)+\beps)$, a random subset of $\cJ$.
Since $\beps$ is $\R^J$-valued, it has a regular conditional distribution $F_{\beps|\bX}(\cdot|\bx)$ given $\bX=\bx$ \citep[Theorem~6.3]{Kallenberg2002}.\footnote{We identify the distribution of a random variable with its cumulative distribution function (CDF).} We fix one version, and compute all conditional expectations and probabilities given $\bX=\bx$ as integrals with respect to this conditional distribution, as in \eqref{eq:p} and \eqref{eq:W} below. They are thereby defined for every $\bx\in\cX$. 
For each $\bx\in\cX$, we define the \emph{conditional choice probability (CCP) correspondence} $\cP(\cdot|\bx):\R^J\rightrightarrows\R^J$ at vector $\bv\in\R^J$ as the set of all CCP vectors that are consistent with utility-maximizing choices given $\bv$:
\begin{align*}
\cP(\bv|\bx):=\Big\{\bmu\in\R^J;\ &\bmu=\E\left[\bxi(\bv,\beps)\middle|\bX=\bx\right]\text{ for }\bxi:\R^J\times\R^J\to\R^J\text{ Borel},\\
&\text{satisfying }\bxi(\bv',\bt)\in\conv\left(\{\bu_j\}_{j\in\cA(\bv'+\bt)}\right)\text{ for all }\bv',\bt\Big\}.
\end{align*}
In this definition, we may think of a $\bxi$ satisfying the constraint as a \emph{choice rule}: given utilities $\bv$ and random utility components $\beps$, it selects an optimal alternative, randomizing over ties according to some particular tie-breaking rule.\footnote{SF require optimality only at the given $\bv$, and only almost surely. Requiring it everywhere leaves $\cP(\bv|\bx)$ unchanged.}


An element of $\cP(\bv|\bx)$ is a choice probability vector, obtained by integrating such a choice rule over $\beps$ given $\bX=\bx$.\footnote{The constraint confines $\bxi$ to the set $\Delta$ in \eqref{eq:simplex}, so the conditional expectation exists.} The utility-maximizing agent is assumed to choose according to $\bxi^*(\bpi(\bX),\beps)$ for a specific choice rule $\bxi^*$.\footnote{Choice rules exist. For example, $(\bv,\bt)\mapsto\bu_{\min\cA(\bv+\bt)}$ is Borel and satisfies the constraint.} 
The corresponding CCP function $\bp:\cX\to\R^J$ is defined by
\begin{equation}\label{eq:p}
\bp(\bx):=\E\left[\bxi^*(\bpi(\bX),\beps)\middle|\bX=\bx\right]=\int_{\R^J}\bxi^*(\bpi(\bx),\bt)F_{\beps|\bX}(\dif \bt|\bx).
\end{equation}
In particular, $\bp(\bx)\in\cP(\bpi(\bx)|\bx)$ for each $\bx\in\cX$. We note that $\bp(\bx)\in\Delta$, $\bx\in\cX$, where $\Delta$ is the probability simplex,
\begin{equation}\label{eq:simplex}
\Delta:=\conv\big(\{\bu_j\}_{j\in\cJ}\big)=\Big\{\bq\in\R^J;\ q_j\geqslant0,\ \sum_{j=1}^Jq_j\leqslant1\Big\}.
\end{equation}
The entries of $\bp(\bx)$ may sum to less than one. As $\bu_0=\bzero$, $1-\sum_{j=1}^J\xi^*_j(\bpi(\bx),\beps)$ is the weight $\bxi^*$ places on alternative 0, so the probability of the outside option is the residual $1-\sum_{j=1}^Jp_j(\bx)$.

\subsection{The surplus function}

A fundamental entity in our analysis is the \emph{surplus function} $W(\cdot|\bx):\R^J\to\R$ \citep{McFadden1978,McFadden1981}, defined at each $\bx\in\cX$ as
\begin{equation}\label{eq:W}
W(\bv|\bx):=\E\left[\max_{j\in\cJ}\langle\bv+\beps,\bu_j\rangle-\max_{j\in\cJ}\langle\beps,\bu_j\rangle\middle|\bX=\bx\right].
\end{equation}
The function $W(\cdot|\bx)$ may be interpreted as the expected surplus of the agent when faced with utilities $\bv$ relative to zero utilities. Here $\bv$ takes the place of $\bpi(\bx)$, so that $\bv$ can be varied, e.g., when computing derivatives, while $\bx$ is held fixed. In the definition of $W(\cdot|\bx)$, we follow \citet{McFadden1981} and subtract the maximum of the random utility components. As $\max_{j\in\cJ}\langle\cdot,\bu_j\rangle$ is 1-Lipschitz with respect to $\left\|\cdot\right\|_\infty$, the integrand in \eqref{eq:W} is bounded by $\|\bv\|_\infty$. The expectation therefore exists under any distribution of $\beps$, even if $\E[|\varepsilon_j|]=+\infty$ for some $j$, and regardless of any dependence between $\bX$ and $\beps$. Computed from the regular conditional distribution fixed in Section~\ref{sec:agent}, \eqref{eq:W} reads
\[
W(\bv|\bx)=\int_{\R^J}\Big[\max_{j\in\cJ}\langle\bv+\bt,\bu_j\rangle-\max_{j\in\cJ}\langle\bt,\bu_j\rangle\Big]F_{\beps|\bX}(\dif\bt|\bx),
\]
so $W(\cdot|\bx)$ is finite, convex and 1-Lipschitz with respect to $\left\|\cdot\right\|_\infty$ for every $\bx\in\cX$, since, for every $\bt$, the integrand has these three properties as a function of $\bv$, and integration preserves them \citep[see also][Theorem 1]{SF2022}. 

 Up to this point, we have carried the conditioning on $\bX=\bx$ in all relevant definitions [$W(\cdot|\bx)$, $\cP(\cdot|\bx)$, $\bp(\bx)$, etc.]. To lighten notation, we henceforth suppress the conditioning on $\bX=\bx$. All formal statements below should be interpreted as being conditional on $\bX=\bx\in\cX$. In particular, $F_\beps$ denotes the conditional distribution $F_{\beps|\bX}(\cdot|\bx)$, and $f_\beps$ its (Lebesgue) density, when it exists.

\section{Review of first-order results}\label{sec:first}

\begin{figure}[t]
\centering
\caption{Illustration of Condition \Cc}\label{fig:C}
\begin{minipage}[c]{0.48\textwidth}
  \centering
  \includegraphics[width=\linewidth]{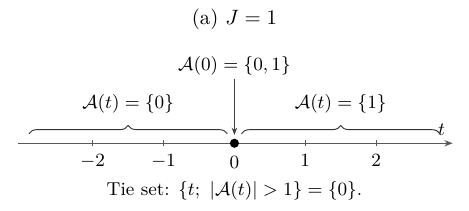}
\end{minipage}\hfill
\begin{minipage}[c]{0.48\textwidth}
  \centering
  \includegraphics[width=\linewidth]{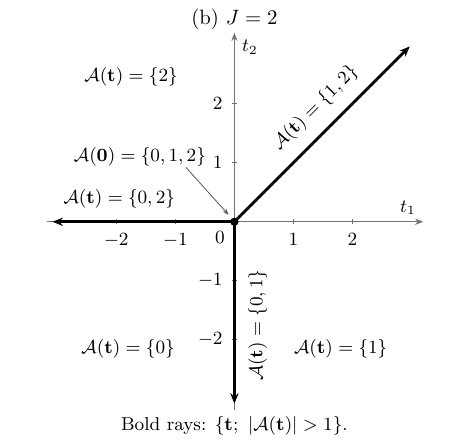}
\end{minipage}
\end{figure}

We consider the following two conditions on the distribution of $\beps$ (conditional on $\bX=\bx$). 
\begin{condition}{C}
For all $\bv\in\R^J$, $\Prob(|\cA(\bv+\beps)|>1)=0$.
\end{condition}
\vspace{-0.6em}
\begin{condition}{S}
For all $\bv,\bv'\in\R^J$, $\bv\neq\bv'\implies\Prob(\cA(\bv+\beps)\cap\cA(\bv'+\beps)=\emptyset)>0$.
\end{condition}
These conditions are equivalent reformulations, in terms of the argmax correspondence, of Conditions C(x) and S(x) in SF (see Items~\ref{B1i3} and \ref{B2i2} of our Propositions~\ref{prop:B1} and \ref{prop:B2}, respectively).
Condition \Cc{} is illustrated in Figure~\ref{fig:C} for $J=1,2$. The figure shows, for a particular value of $\bv$ (namely, $\bv$ is set at the origin in $\R^J$), the boundary where utility ties occur. Condition \Cc{} requires that this set has mass zero for any $\bv$. For $J=1$, it is necessary and sufficient for Condition \Cc{} that $F_\beps$ is continuous, corresponding to the distribution of $\beps$ being atomless (illustrated in Figure~\ref{fig:C}(a)). For $J>1$, continuity of $F_\beps$ is necessary, but no longer sufficient, for Condition \Cc{} to hold.\footnote{\label{fn:cdf}Note that $F_\beps(-\bv)=\Prob(\beps\leqslant-\bv)=\Prob(0\in\cA(\bv+\beps))$. As for any CDF, $F_\beps$ is continuous at $-\bv$ if and only if the boundary $\{\bt\leqslant-\bv;\ t_j=-v_j\text{ for some }j\}$ of the orthant has probability zero, that is, if and only if the outside option ties with an inside alternative with probability zero, $\Prob(\{0\}\subsetneq\cA(\bv+\beps))=0$. Condition \Cc{} rules out all ties, so continuity is necessary, but continuity does not rule out ties among inside alternatives.} Indeed, looking at Figure~\ref{fig:C}(b) for the case $J=2$, Condition \Cc{} requires at $\bv=(0,0)$ that no probability mass resides on the union of the highlighted line segments (generally, for $J>1$, on a union of pieces of hyperplanes), which is a strictly stronger statement than having no atoms. As a tie between alternatives $i$ and $j$ at $\bv$ requires $\varepsilon_j-\varepsilon_i=v_i-v_j$ (with $v_0:=0$), Condition \Cc{} holds whenever each utility difference $\varepsilon_j-\varepsilon_i$, $i\neq j\in\cJ$, is absolutely continuous, in particular whenever $\beps$ has a density on $\R^J$ \citep[Proposition 1]{SF2022}.\footnote{More precisely, Condition \Cc{} holds if and only if no utility difference has an atom, since lowering the utilities of all other alternatives relative to those of $i$ and $j$ makes the probability of a tie between $i$ and $j$ approach $\Prob(\varepsilon_j-\varepsilon_i=v_i-v_j)$.} \citet[Theorem 4]{SF2022} show that Condition \Cc{} is equivalent to the choice probability correspondence $\cP$ being single-valued and equal to the gradient of the (then differentiable) surplus function defined in \eqref{eq:W}.

Condition \Sc{} is illustrated in Figure~\ref{fig:S} for $J=1,2$, which shows the points $\{\bt\in\R^J;\ \cA(\bt)\cap\cA(\bt+\bh)=\emptyset\}$ corresponding to the set of $\beps$ values for which a utility change of $\bh$ from the origin baseline induces the agent to alter her choice (here, $\bv$ is set at the origin, with $\bv'=\bv+\bh=\bh$ for some $\bh\in\R^J$). Condition \Sc{} requires that any such set has positive mass; hence, it is a condition on the support of $\beps$. For $J=1$ (illustrated in Figure~\ref{fig:S}(a)), the set in question is precisely the open interval from $0$ to $-h$ (generally, from $-v$ to $-v'$), with Condition \Sc{} then equivalent to full support. For $J>1$, the set becomes an unbounded, open subset of the space (illustrated as the gray area in Figure~\ref{fig:S}(b)) whose shape and size depend on the deviation $\bv'-\bv$ (here, $\bh$) from the baseline $\bv$ (here, $\bzero$). In particular, Condition \Sc{} makes no promises about the probability mass contained in any bounded subset, making it strictly weaker than full support. \citet[Theorem 5]{SF2022} show that Condition \Sc{}, the dual of Condition \Cc{}, is equivalent to the inverse choice probability correspondence $\cP^{-1}$ being single-valued and equal to the gradient of the (then almost differentiable) conjugate surplus function $W^*$, defined by $W^*(\bq):=\sup_{\bv\in\R^J}\{\langle\bq,\bv\rangle-W(\bv)\}$.

These findings fully characterize the first-order theory for the ARUM. We next develop a corresponding higher-order theory, which entails quantitative curvature and metric regularity properties (local strong convexity, Lipschitz gradients).

\section{Higher-order theory}\label{sec:higher}

To develop a higher-order theory, we first recall local notions of strong convexity, Lipschitz continuity and strong monotonicity, and extend them to convex functions that need not be differentiable and to correspondences that need not be single-valued, such as $\cP$ and $\cP^{-1}$. We then introduce quantitative versions of Conditions \Cc{} and \Sc{} and show that they characterize when $\cP$ and $\cP^{-1}$, respectively, reduce to locally Lipschitz continuous functions. Finally, we combine the two conditions.
\subsection{Definitions}\label{sec:defs}

\begin{figure}[t]
\centering
\caption{Illustration of Condition \Sc}\label{fig:S}
\begin{minipage}[c]{0.48\textwidth}
  \centering
  \includegraphics[width=\linewidth]{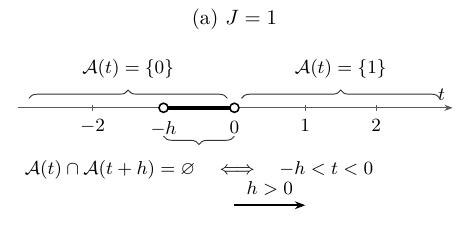}
\end{minipage}\hfill
\begin{minipage}[c]{0.48\textwidth}
  \centering
  \includegraphics[width=\linewidth]{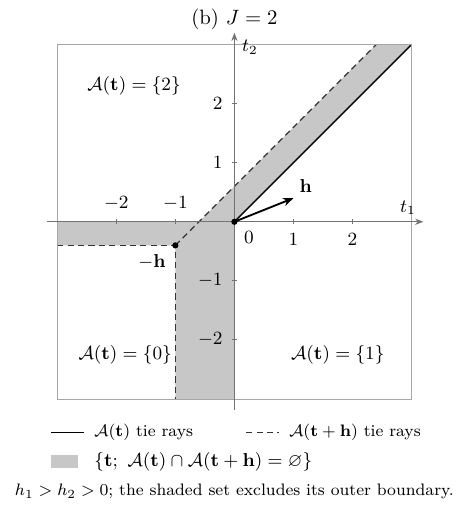}
\end{minipage}
\end{figure}

We denote the domain, range (or image) and graph of a correspondence $\brho:\R^m\rightrightarrows\R^m$ by \begin{align*} \dom\brho&:=\{\bx\in\R^m;\ \brho(\bx)\neq\emptyset\},\\ \range\brho&:=\{\by\in\R^m;\ \by\in\brho(\bx)\text{ for some }\bx\in\R^m\}\quad\text{and}\\ \graph\brho&:=\{(\bx,\by)\in\R^m\times\R^m;\ \by\in\brho(\bx)\}, \end{align*} respectively. For instance, $\graph\partial f$ consists of the pairs $(\bx,\by)$ such that $\by$ is a subgradient of $f$ at $\bx$.  We need three definitions, each extending a standard notion that we recall first; the first two are adapted from \citet[Theorem 4.1]{GoebelRockafellar2008}. Recall that a proper convex function $f:\R^m\to\R\cup\{+\infty\}$ is (globally) \emph{strongly convex} if there is a constant $\sigma\in(0,\infty)$ such that
\begin{equation}\label{eq:sc}
f((1-\lambda)\bx_1+\lambda\bx_2)\leqslant(1-\lambda)f(\bx_1)+\lambda f(\bx_2)-\frac\sigma2\lambda(1-\lambda)\cdot\|\bx_1-\bx_2\|^2
\end{equation}
for all $\bx_1,\bx_2\in\dom f$ and all $\lambda\in[0,1]$. We say that $f$ is \emph{strongly convex on} $\cC\subseteq\dom f$ if there is a constant $\sigma=\sigma(\cC)\in(0,\infty)$ such that \eqref{eq:sc} holds for all $\bx_1,\bx_2\in\cC$ and all $\lambda\in[0,1]$. 

\begin{definition}[Almost local strong convexity]\label{def:alsc}
A proper, lower semicontinuous, and convex function $f:\R^m\to\R\cup\{+\infty\}$ is \emph{almost locally strongly convex} if for each compact subset $\cS$ of $\graph\partial f$ there is a constant $\sigma=\sigma(\cS)\in(0,\infty)$ such that
\begin{equation}\label{alsc}
    (\bx_1,\by_1),(\bx_2,\by_2)\in\cS\implies f(\bx_2)\geqslant f(\bx_1)+\langle\by_1,\bx_2-\bx_1\rangle+\frac\sigma2\cdot\|\bx_2-\bx_1\|^2.
\end{equation}

It is almost locally strongly convex on $A\subseteq\dom\partial f$ if (\ref{alsc}) holds for every compact $\cS\subseteq\graph\partial f\cap(A\times\R^m)$.
\end{definition}



 If $f$ is finite, it can be shown that $f$ is almost locally strongly convex if and only if it is strongly convex on every compact convex set \citep[cf.][Proposition 4.2]{GoebelRockafellar2008}. We then drop the ``almost'' qualifier and call $f$ \emph{locally strongly convex}.


Recall that a (single-valued) mapping $\bff:A\to\R^m$ is \emph{locally Lipschitz continuous} on $A\subseteq\R^m$ if for each compact subset $\cK\subseteq A$ there is a constant $L=L(\cK)\in(0,\infty)$ such that
\[
\bx_1,\bx_2\in\cK\implies\|\bff(\bx_1)-\bff(\bx_2)\|\leqslant L\cdot\|\bx_1-\bx_2\|.
\]
Also, we say that $\bff$ is \emph{locally strongly monotone} on $A\subseteq\R^m$ if for each compact $\cK\subseteq A$ there is a constant $\sigma=\sigma(\cK)\in(0,\infty)$ so that
\[
\bx_1,\bx_2\in\cK\implies\langle\bx_1-\bx_2,\bff(\bx_1)-\bff(\bx_2)\rangle\geqslant\sigma\cdot\|\bx_1-\bx_2\|^2.
\]
More generally, $\bff$ is said to be monotone if the inner product is nonnegative, and strictly monotone if it is positive whenever $\bx_1\neq\bx_2$. These notions generalize the monotonicity of real-valued functions. If $A=\R^m$ and $\bff$ is strictly monotone, each $f_j$ is strictly increasing in its own argument, i.e., $f_j(\bx+c\cdot\bu_j)>f_j(\bx)$ for every $j\in\{1,2,\dots,m\}$, $c>0$ and $\bx\in\R^m$. 

\begin{definition}[Local strong monotonicity of a correspondence; graph notion]\label{def:lsm}
A correspondence $\brho:\R^m\rightrightarrows\R^m$ is \emph{locally strongly monotone relative to its graph} if for each compact subset $\cS$ of $\graph\brho$ there is a constant $\sigma=\sigma(\cS)\in(0,\infty)$ such that
\[
(\bx_1,\by_1),(\bx_2,\by_2)\in\cS\implies\langle\bx_1-\bx_2,\by_1-\by_2\rangle\geqslant\sigma\cdot\|\bx_1-\bx_2\|^2.
\]
$\brho$ is said to be monotone if the inner product is nonnegative, and strictly monotone if it is positive whenever $\bx_1\neq\bx_2$.
\end{definition}

This definition extends local strong monotonicity to correspondences, requiring the inequality for all elements of $\brho(\bx_1)$ and $\brho(\bx_2)$ within a compact piece of the graph. It reduces to local strong monotonicity whenever $\brho$ is single-valued and continuous on an open domain.\footnote{The part of the graph above a compact set $\cK$ is then the image of $\cK$ under the continuous map $\bx\mapsto(\bx,\brho(\bx))$, hence compact, and every compact piece of the graph lies above a compact set, namely its projection onto the domain.} In this case, requiring the inequality on compact pieces of the graph is thus the same as requiring it on compact subsets of the domain.


Finally, recall that the \emph{Hausdorff} distance $d_H$ between nonempty subsets $A,B\subseteq\R^m$ is defined by
\[
d_H(A,B):=\max\big\{\sup\nolimits_{\bx\in A}\inf\nolimits_{\by\in B}\|\bx-\by\|,\ \sup\nolimits_{\by\in B}\inf\nolimits_{\bx\in A}\|\bx-\by\|\big\}.
\]
For closed sets $A$ and $B$, $d_H(A,B)=0$ if and only if $A=B$, and $d_H(A,B)$ is finite if $A$ and $B$ are bounded, so $d_H$ is a metric on the nonempty compact subsets of $\R^m$. We also write $d(A,B):=\inf_{\bx\in A,\by\in B}\|\bx-\by\|$ for the \emph{Euclidean} distance between $A$ and $B$. Unlike $d_H$, the Euclidean distance vanishes whenever $A$ and $B$ intersect.

\begin{definition}[Local Lipschitz continuity of a correspondence; Hausdorff]\label{def:llh}
A correspondence $\brho:\R^m\rightrightarrows\R^m$ is \emph{locally Lipschitz continuous with respect to the Hausdorff distance} if for each compact subset $\cK\subseteq\dom\brho$ there is a constant $\sigma=\sigma(\cK)\in(0,\infty)$ such that
\[
\bx_1,\bx_2\in\cK\implies d_H(\brho(\bx_1),\brho(\bx_2))\leqslant\sigma\cdot\|\bx_1-\bx_2\|.
\]
$\brho$ is said to be \emph{locally bi-Lipschitz continuous with respect to the Hausdorff distance} if for each compact $\cK\subseteq\dom\brho$ there is a constant $\sigma=\sigma(\cK)\in(0,\infty)$ such that
\[
\bx_1,\bx_2\in\cK\implies\frac1\sigma\cdot\|\bx_1-\bx_2\|\leqslant d_H(\brho(\bx_1),\brho(\bx_2))\leqslant\sigma\cdot\|\bx_1-\bx_2\|.
\]
\end{definition}

\subsection{Lipschitzean Williams--Daly--Zachary theorem}

To strengthen the conclusion of the Williams--Daly--Zachary theorem, we introduce the following quantitative version of Condition \Cc{}.
\begin{condition}{\Cp}
For every compact $\cK\subseteq\R^J$ there is a constant $\sigma=\sigma(\cK)\in(0,\infty)$ such that
\begin{equation}\label{eq:Cp}
\bv,\bv'\in\cK\implies\Prob(\cA(\bv+\beps)\cap\cA(\bv'+\beps)=\emptyset)\leqslant\sigma\cdot\|\bv-\bv'\|.
\end{equation}
\end{condition}
Condition \Cp{} bounds the probability that the utility-maximizing agent alters her choice, when the baseline utility changes from $\bv$ to $\bv'$, by a multiple of $\|\bv-\bv'\|$. For $J\in\{1,2\}$, this probability is the mass of the gray areas in Figure~\ref{fig:S} (with $\bv=\bzero$ and $\bv'=\bh$). Condition \Cp{} thus requires not only that utility ties have probability zero, but that the probability of $\beps$ lying within distance $\delta$ of a tie, that is, of a $\bt$ at which $\bv+\bt$ has several optimal alternatives, is at most proportional to $\delta$, locally uniformly in $\bv$.\footnote{If $\beps$ lies within distance $\delta$ of a $\bt$ at which some $j\geqslant1$ is optimal at $\bv+\bt$ together with another alternative, then $j$ is the only optimal alternative at $\bv+2\delta\bu_j+\beps$ but not optimal at $\bv-2\delta\bu_j+\beps$. Applying \eqref{eq:Cp} to $\bv\pm2\delta\bu_j$, $j=1,\dots,J$, bounds the probability of this event by $4J\sigma\delta$. Taking $\bt=\beps$ shows that ties have probability zero.} 
Our first main result gives properties of $\cP$, $W$ and $W^*$ that are each equivalent to Condition \Cp.

\begin{theorem}[Lipschitzean Williams--Daly--Zachary]\label{thm:WDZ}
Condition \Cp{} is equivalent to each of the following:
\begin{enumerate}
\item\label{wdz1} $\cP$ is everywhere single-valued and locally Lipschitz continuous.
\item\label{wdz2} $\cP^{-1}$ is locally strongly monotone relative to its graph.
\item\label{wdz3} $W$ is differentiable and $\nabla W$ is locally Lipschitz continuous.
\item\label{wdz4} $W^*$ is almost locally strongly convex.
\item\label{wdz5} $\cP$ is locally Lipschitz continuous with respect to the Hausdorff distance.
\end{enumerate}
In this case, $\dom\cP=\range\cP^{-1}=\dom W=\R^J$, and $\cP$ reduces to $\nabla W$, i.e., $\cP(\bv)$ consists of the vector $\nabla W(\bv)$ alone for all $\bv\in\R^J$.
\end{theorem}

By the differential Williams--Daly--Zachary theorem \citep[Theorem 4]{SF2022}, Condition \Cc{} is equivalent to $\cP$ being single-valued and equal to $\nabla W$. Item~\ref{wdz1} of Theorem~\ref{thm:WDZ} shows that Condition \Cp{} characterizes when $\cP$ is, in addition, locally Lipschitz continuous. Item~\ref{wdz5} characterizes Condition \Cp{} without presupposing that $\cP$ is single-valued. We relate Theorem~\ref{thm:WDZ} to existing results in Section~\ref{sec:relation}.

We next give simple sufficient conditions.

\begin{proposition}\label{prop:Cplus}\leavevmode
\begin{enumerate}
\item\label{cp1} If each utility difference $\varepsilon_j-\varepsilon_i$, $i\neq j\in\cJ$, is absolutely continuous with a bounded density, then Condition \Cp{} is satisfied, and $\cP$ is globally Lipschitz continuous.
\item\label{cp2} If $F_\beps$ is absolutely continuous on $\R^J$ with a bounded density $f_\beps$ satisfying
\[
\limsup_{\|\bt\|\to\infty}f_\beps(\bt)\cdot\|\bt\|^{a}<\infty\qquad\text{for some }a>J-1,
\]
then each utility difference is absolutely continuous with a bounded density, so the conclusions of Item~\ref{cp1} hold.
\end{enumerate}
\end{proposition}

The bounded-density criterion in Item~\ref{cp1} of Proposition~\ref{prop:Cplus} is closely related to \citet[Theorem~2]{MNS2022}, whose proof uses bounds on the densities of pairwise utility differences to establish global Lipschitz continuity of choice probabilities and strong convexity of conjugate surplus. Our first sufficient condition requires neither a joint density of the normalized shocks, full support, nor finite first moments. Its proof bounds changes in choice probabilities directly through changes in choice events.

The tail condition in Item~\ref{cp2} of Proposition~\ref{prop:Cplus} holds for densities that decay faster than any power of $\|\bt\|$, such as nondegenerate normal densities. For the logit and nested logit models, Item~\ref{cp1} is verified directly in Section~\ref{sec:workhorse}, as utility differences are then logistic. For $J>1$, boundedness of $f_\beps$ alone does not suffice for Item~\ref{cp1}, since the density of a utility difference integrates $f_\beps$ over a hyperplane of dimension $J-1$. The tail condition bounds these integrals, as $(1+\|\bt\|)^{-a}$ is integrable over such a hyperplane when $a>J-1$. The condition in Item~\ref{cp1} requires no density of $\beps$ itself on $\R^J$ (Example~\ref{ex:3} in Appendix~\ref{app:examples}), and it is preserved under the addition of random variables independent of $\beps$.


\subsection{Lipschitzean Hotz--Miller theorem}

To strengthen the Hotz--Miller theorem, we introduce the following quantitative version of Condition \Sc{}.
\begin{condition}{\Sp}
For every compact $\cK\subseteq\R^J$ there is a constant $\sigma=\sigma(\cK)\in(0,\infty)$ such that
\begin{equation}\label{eq:Sp}
\bv,\bv'\in\cK\implies\Prob(\cA(\bv+\beps)\cap\cA(\bv'+\beps)=\emptyset)\geqslant\sigma\cdot\|\bv-\bv'\|.
\end{equation}
\end{condition}
Condition \Sp{} mirrors Condition \Cp{} and bounds the probability mass of the gray areas in Figure~\ref{fig:S} from below by a multiple of $\|\bh\|$. In other words, the distribution of $\beps$ places enough mass near the set where ties occur (the highlighted point and line segments in Figure~\ref{fig:C}) for the probability of a change of choice to grow at least linearly in $\|\bh\|$. 

Our second main result is the counterpart for Condition \Sp{} of the differential Hotz--Miller theorem \citep[Theorem 5]{SF2022}.

\begin{theorem}[Lipschitzean Hotz--Miller]\label{thm:HM}
Condition \Sp{} is equivalent to each of the following:
\begin{enumerate}
\item\label{hm1} $\cP$ is locally strongly monotone relative to its graph.
\item\label{hm2} $\cP^{-1}$ is single-valued and locally Lipschitz continuous on its domain.
\item\label{hm3} $W$ is locally strongly convex.
\item\label{hm4} $W^*$ is almost differentiable and $\nabla W^*$ is locally Lipschitz continuous on $\inte\Delta$.
\item\label{hm5} For every compact $\cK\subseteq\R^J$ there is a constant $\sigma=\sigma(\cK)\in(0,\infty)$ so that for $\bv,\bv'\in\cK$,
\[
d(\cP(\bv),\cP(\bv'))\geqslant\sigma\cdot\|\bv-\bv'\|.
\]
\end{enumerate}
In this case, $\dom\cP^{-1}=\range\cP=\dom\nabla W^*=\inte\Delta$, and $\cP^{-1}$ reduces to $\nabla W^*$, i.e., $\cP^{-1}(\bq)$ consists of the vector $\nabla W^*(\bq)$ alone for $\bq\in\inte\Delta$, while $\cP^{-1}(\bq)=\emptyset$ for $\bq\notin\inte\Delta$.
\end{theorem}

In Item~\ref{hm2}, single-valuedness on all of $\dom\cP^{-1}$ forces $\dom\cP^{-1}=\inte\Delta$. Indeed, if $\bq\in\cP(\bv)$ has $q_j=0$ for some $j\in\cJ$, with $q_0:=1-\sum_{i\geqslant1}q_i$, a choice rule realizing $\bq$ almost surely selects optimal alternatives other than $j$. These remain optimal when the utility of $j$ is lowered relative to all other alternatives, so $\cP^{-1}(\bq)$ contains a half-line, breaking with single-valuedness at $\bq$.


By the differential Hotz--Miller theorem, Condition \Sc{} is equivalent to $\cP^{-1}$ being single-valued and equal to $\nabla W^*$. Item~\ref{hm2} shows that Condition \Sp{} characterizes when $\cP^{-1}$ is, in addition, locally Lipschitz continuous. Unlike in Theorem~\ref{thm:WDZ}, where $\cP$ can be globally Lipschitz continuous (Proposition~\ref{prop:Cplus}), the constants in Theorem~\ref{thm:HM} must depend on the compact set, since $\cP^{-1}$ maps the bounded set $\inte\Delta$ onto the unbounded set $\R^J$, which rules out global Lipschitz continuity. We comment further on the items in Section~\ref{sec:relation}. Under absolute continuity, we highlight a simple sufficient condition.

\begin{proposition}\label{prop:Splus}
Assume that $F_\beps$ is absolutely continuous on $\R^J$ with density function $f_\beps$. If $f_\beps$ is locally bounded away from zero, then Condition \Sp{} is satisfied.
\end{proposition}

Proposition~\ref{prop:Splus} applies, for example, to continuous and strictly positive densities, such as nondegenerate normal densities and the densities of $\beps$ in the logit, nested logit and mixed logit models (see Section~\ref{sec:workhorse}). Its condition is sufficient but not necessary for Condition \Sp, as Condition \Sp{} holds in Example~\ref{ex:4} although $\varepsilon$ has an atom.

\subsection{Locally Lipschitzeomorphic demand}

Theorems~\ref{thm:WDZ} and~\ref{thm:HM} are dual, with Conditions \Cp{} and \Sp{} yielding symmetric statements about $\cP$ and $\cP^{-1}$. Assuming both, we arrive at our third main result.

\begin{theorem}[Locally Lipschitzeomorphic demand]\label{thm:both}
Conditions \Cp{} and \Sp{} are jointly equivalent to each of the following:
\begin{enumerate}
\item\label{both1} $\cP$ is everywhere single-valued, locally Lipschitz and locally strongly monotone.
\item\label{both2} $\cP^{-1}$ is single-valued, locally Lipschitz and locally strongly monotone on its domain.
\item\label{both3} $W$ is differentiable and locally strongly convex on $\R^J$, and its gradient $\nabla W$ is locally Lipschitz and locally strongly monotone on $\R^J$.
\item\label{both4} $W^*$ is almost differentiable and almost locally strongly convex on $\inte\Delta$, and its gradient $\nabla W^*$ is locally Lipschitz and locally strongly monotone on $\inte\Delta$.
\item\label{both5} $\cP$ is locally bi-Lipschitz continuous with respect to the Hausdorff distance.
\end{enumerate}
In this case, $\dom\cP=\range\cP^{-1}=\dom W=\R^J$, $\dom\cP^{-1}=\range\cP=\dom\nabla W^*=\inte\Delta$, and $\cP$ reduces to a one-to-one function from $\R^J$ onto $\inte\Delta$ that is both locally Lipschitz continuous and locally strongly monotone in both directions, with $\cP(\cdot)=\{\nabla W(\cdot)\}$ on $\R^J$ and $\cP^{-1}(\cdot)=\{\nabla W^*(\cdot)\}$ on $\inte\Delta$.
\end{theorem}

We conclude this section by combining Propositions~\ref{prop:Cplus} and~\ref{prop:Splus}.\footnote{The tail condition bounds $f_\beps$ outside some ball, and local boundedness bounds it on that ball. Hence $f_\beps$ is bounded, and Item~\ref{cp2} of Proposition~\ref{prop:Cplus} applies.}

\begin{corollary}\label{cor:both}
Assume that $F_\beps$ is absolutely continuous on $\R^J$ with density function $f_\beps$. If $\limsup_{\|\bt\|\to\infty}f_\beps(\bt)\cdot\|\bt\|^{a}<\infty$ for some $a>J-1$, and $f_\beps$ is locally bounded away from zero and infinity, then Conditions \Cp{} and \Sp{} are simultaneously satisfied, and the assertions of Theorem~\ref{thm:both} hold.
\end{corollary}


\section{Relationship to existing results}\label{sec:relation}

Our results build directly on SF, who introduced Conditions \Cc{} and \Sc{}. In that paper, Condition \Cc{} is shown to be equivalent to single-valuedness of the conditional choice probability correspondence $\cP$, to everywhere differentiability of the surplus function $W$, and to almost strict convexity of the conjugate surplus function $W^*$. Symmetrically, Condition \Sc{} is equivalent to single-valuedness of the inverse choice probability correspondence $\cP^{-1}$, to strict convexity of $W$, and to almost differentiability of $W^*$.

The present paper strengthens these first-order characterizations by introducing Conditions \Cp{} and \Sp, which impose \emph{quantitative} rather than merely qualitative restrictions on choice behavior. By Items~\ref{wdz1}, \ref{wdz3} and~\ref{wdz4} of Theorem~\ref{thm:WDZ} and \citet[Theorem 4]{SF2022}, we see that Condition \Cp{} is stronger than Condition \Cc{}. Analogously, by Items~\ref{hm2}, \ref{hm3} and~\ref{hm4} of Theorem~\ref{thm:HM} and \citet[Theorem 5]{SF2022}, it follows that Condition \Sp{} is stronger than Condition \Sc{}.

Theorems~\ref{thm:WDZ} and~\ref{thm:HM} combine two kinds of equivalences. Given $\cP=\partial W$ and $\cP^{-1}=\partial W^*$ \citep[Theorems 1 and 2]{SF2022}, the equivalences among Items~\ref{wdz1}--\ref{wdz4} of Theorem~\ref{thm:WDZ} and among Items~\ref{hm1}--\ref{hm4} of Theorem~\ref{thm:HM} follow from convex analysis (\citealp[Theorem 25.1]{Rockafellar1970}; \citealp[Theorem 4.1 and Corollary 4.3]{GoebelRockafellar2008}). What is specific to the ARUM is the link between these properties and the distribution of $\beps$, namely the equivalence of Condition \Cp{} with Item~\ref{wdz1} of Theorem~\ref{thm:WDZ} and of Condition \Sp{} with Item~\ref{hm1} of Theorem~\ref{thm:HM}. For Condition \Cp, the link is direct, as changes in choice probabilities and the probability that the choice changes bound each other. It is less direct for Condition \Sp, since a switch between two alternatives whose utilities change by similar amounts contributes little to $\langle\bv'-\bv,\by'-\by\rangle$ for $\by\in\cP(\bv)$ and $\by'\in\cP(\bv')$. Lemma~\ref{lem:flow} handles this by splitting the move from $\bv$ to $\bv'$ into at most $J$ steps, in each of which a set of alternatives is raised by a common amount relative to the others.

A closely related quantitative analysis is provided by \citet{MNS2022}. Their standing Assumption~1 imposes joint absolute continuity, full support, and finite means, and their derivation in Section~2.2.2 proceeds through bounds on the Hessian of the surplus function. In particular, their proof of Lemma~3 explicitly establishes Lipschitz continuity of the surplus gradient, which is the vector of choice probabilities. Their resulting strong convexity property concerns, after normalization, the conjugate surplus $W^*$. Theorem~\ref{thm:WDZ} characterizes the corresponding local properties through Condition~\Cp{}, using switching probabilities and subgradients without requiring twice differentiability of surplus or a joint density of the shocks. Theorem~\ref{thm:HM} addresses the complementary curvature property: local strong convexity of $W$ and local Lipschitz continuity of inverse demand. Condition~\Sp{} characterizes these properties even when forward demand is set-valued (Example~\ref{ex:4}).

\citet[Lemma~1 and Proposition~3]{Melo2025} establishes global Lipschitz continuity of choice probabilities and strong convexity of conjugate surplus. His Assumptions~1 and~2 impose joint absolute continuity, full support, zero means, and a bound on the trace of the surplus Hessian. Theorem~\ref{thm:WDZ} characterizes local Lipschitz continuity through Condition~\Cp{}, without requiring second derivatives or these distributional restrictions. Condition~\Sp{} separately characterizes locally Lipschitz inverse demand.

Conditions \Cp{} and \Sp{} give rise to monotonicity and metric characterizations (Items~\ref{wdz2} and~\ref{wdz5} of Theorem~\ref{thm:WDZ}, and Items~\ref{hm1} and~\ref{hm5} of Theorem~\ref{thm:HM}). These are quantitative versions of first-order properties. A proper convex function is almost strictly convex if and only if its subdifferential is strictly monotone in the sense of Definition~\ref{def:lsm}.\footnote{Both properties fail exactly when $f$ is affine on a segment in $\dom\partial f$, where all points share a subgradient.} Hence Condition \Cc{} is equivalent to strict monotonicity of $\cP^{-1}=\partial W^*$, and Condition \Sc{} to strict monotonicity of $\cP=\partial W$; Item~\ref{wdz2} of Theorem~\ref{thm:WDZ} and Item~\ref{hm1} of Theorem~\ref{thm:HM} are the corresponding locally strong versions. Likewise, Conditions \Cc{} and \Sc{} are equivalent to Hausdorff continuity of $\cP$ and to $d_H(\cP(\bv),\cP(\bv'))>0$ for all $\bv\neq\bv'$, respectively (Propositions~\ref{prop:B1} and~\ref{prop:B2}), and Item~\ref{wdz5} of Theorem~\ref{thm:WDZ} and Item~\ref{hm5} of Theorem~\ref{thm:HM} are the corresponding quantitative versions.

The case $J=1$ makes the conditions transparent. Then $\cA(v+t)\cap\cA(v'+t)=\emptyset$ if and only if $t$ lies strictly between $-v$ and $-v'$, so Conditions \Cp{} and \Sp{} bound $\Prob(a<\varepsilon<b)$ from above and below, respectively, by multiples of $b-a$ for $a<b$ in a compact set. Condition \Cp{} thus states that $F_\beps$ is locally Lipschitz continuous, a quantitative form of continuity (Condition \Cc{}), and Condition \Sp{} that $F_\beps$ increases at least linearly on compact sets, a quantitative form of strict monotonicity (Condition \Sc{}). With a (Lebesgue) density, Conditions \Cp{} and \Sp{} state that $f_\beps$ is locally essentially bounded and locally essentially bounded away from zero, respectively. The strengthenings are strict. A density that diverges at a point satisfies Condition \Cc{} but not \Cp{} (Example~\ref{ex:1}), and a density with full support that tends to zero at a point satisfies Condition \Sc{} but not \Sp{} (Example~\ref{ex:2}). The two conditions are also independent. An atom violates Condition \Cc{} but is compatible with \Sp{} (Example~\ref{ex:4}), so Condition \Sp{} does not require a density, and a gap in the support violates Condition \Sc{} but is compatible with \Cp. For $J>1$, Condition \Cp{} does not require a density either (Example~\ref{ex:3}).

When Condition \Cc{} fails, the ARUM is an incomplete model in the sense of the literature on models with set-valued predictions \citep[e.g.,][]{BMM2011}, as $\cA(\bpi(\bX)+\beps)$ may be set-valued and $\cP(\bv|\bx)$ is then the set of model-predicted choice probabilities. \citet{KaidoMolinari2025} develop inference for partially identified parameters in such models that remains valid under misspecification. In the ARUM, additive separability yields more structure, as $\cP=\partial W$ and the identified set for $\bpi(\bx)$ is $\partial W^*(\bp(\bx)|\bx)$ \citep[Theorem 3]{SF2022}. This set is a singleton under Condition \Sc{}, even if $\cP(\bpi(\bx))=\partial W(\bpi(\bx))$ is set-valued (Example~\ref{ex:4}), and it varies locally Lipschitz continuously under Condition \Sp.

Our results also relate to recent work on estimation. \citet{LinYinLiu2026} use the Fenchel--Young loss \citep{Blondel2020} to develop estimators for discrete choice models in a representative agent setting, where agents maximize expected utility net of a convex perturbation term. Additive random utility models fit into this framework by taking the perturbation to be the conjugate surplus $W^*$, so that the loss at systematic utility $\bv$ and observed choice $\by$ is $W(\bv)-\langle\bv,\by\rangle$, up to a term not depending on $\bv$. Their consistency and asymptotic normality results (their Theorems 1 and 2) rest on identification of the parameters from the choice probabilities and on moment and regularity conditions on the score and Hessian of the loss. Under Conditions \Cc{} and \Sc{}, $\nabla W$ is injective, so identification reduces to identification from systematic utilities (cf.\ their Lemma 2). Under Conditions \Cp{} and \Sp{}, the loss is, in addition, locally strongly convex in $\bv$ with a locally Lipschitz gradient $\nabla W(\bv)-\by$, while $W$ need not be twice differentiable. If the corresponding estimator of systematic utility converges at a parametric rate, local Lipschitz continuity of $\nabla W$ carries this rate over to the implied choice probabilities (see Section~\ref{sec:rate}).

\section{Applications}\label{sec:applications}

We next turn to the use of these results. We first verify Conditions \Cp{} and \Sp{} for the standard models of discrete choice. We then show that, under these conditions, demand inversion estimators inherit their rate of convergence from the underlying choice probability estimators, and finally that the conditions locally bound demand derivatives and the markups implied by Bertrand--Nash pricing.

\subsection{Workhorse models}\label{sec:workhorse}

Propositions~\ref{prop:Cplus} and~\ref{prop:Splus} cover the standard specifications. Write $\varepsilon_j=\zeta_j-\zeta_0$, where $\zeta_0,\dots,\zeta_J$ are the random utility components before normalization.

\textbf{Logit.} With $\{\zeta_j\}$ i.i.d.\ standard type-1 extreme value (standard Gumbel), each utility difference $\varepsilon_j-\varepsilon_i$ is standard logistic, with a bounded density, and $\beps$ has a continuous and strictly positive density. Conditions \Cp{} and \Sp{} hold, and $\cP$ is globally Lipschitz continuous.

\textbf{Nested logit.} With the generalized extreme value distribution of nested logit and a common nesting parameter $\tau\in(0,1]$,  utility differences within a nest are logistic with scale $\tau$, and all other utility differences are standard logistic. Their densities are bounded by a multiple of $1/\tau$, so Condition \Cp{} holds and $\cP$ is globally Lipschitz continuous with a constant of order $1/\tau$, reflecting that alternatives within a nest become perfect substitutes as $\tau\downarrow0$. The density of $\beps$ is continuous and strictly positive, so Condition \Sp{} holds as well.\footnote{For explicit global smoothness bounds in nested logit and the broader generalized nested logit class, see \citet[Corollary~4 and Example~2]{MNS2022}.}

\textbf{Probit.} With $\beps\sim N(\bzero,\boldsymbol{\Sigma})$ and $\boldsymbol{\Sigma}$ positive definite, each utility difference is normal with positive variance, and the density of $\beps$ is continuous and strictly positive. By Corollary~\ref{cor:both}, Conditions \Cp{} and \Sp{} hold.

\textbf{Mixed logit.} Let $\varepsilon_j=Z_j+\zeta_j-\zeta_0$, with $\zeta_j$ as in logit and where $(Z_1,\dots,Z_J)$ is distributed independently of $(\zeta_0,\dots, \zeta_J)$ but is otherwise unrestricted. 
Each utility difference is a standard logistic variable plus an independent variable, so its density is an average of shifted logistic densities and is bounded by the same constant. Condition \Cp{} therefore holds for every mixing distribution. The density of $\beps$ is the logit density averaged over shifts by $(Z_1,\dots,Z_J)$, which is continuous and strictly positive, so Condition \Sp{} holds as well. Integrability of the random utility components is not needed either, as i.i.d.\ Cauchy variables satisfy both conditions (Example~\ref{ex:5}). Independence of $(Z_1,\dots,Z_J)$ from the logit terms does matter, however, since $Z_j:=\zeta_0-\zeta_j$ gives $\beps=\bzero$, violating Condition \Cc{}.


\subsection{Rate stability of demand inversion}\label{sec:rate}

We illustrate the implications of Theorems~\ref{thm:WDZ} and~\ref{thm:HM} by analyzing a standard class of demand inversion estimators for systematic utility. Curvature bounds support optimization guarantees in \citet{MNS2022} and regret bounds for online learning in \citet{Melo2025}. Here, local Lipschitz continuity of inverse demand controls the propagation of statistical estimation errors. 

To this end, let $\{\widehat\bp_n\}_{n=1}^\infty$ be a sequence of random elements in $\R^J$ converging in probability to some choice probability (or demand) vector $\bp\in\inte\Delta$. We treat the distribution of $\beps$, and hence $W^*$, as known. Under Conditions \Cc{} and \Sc{}, \citet[Theorem 7]{SF2022} establish that the systematic utility vector $\bpi$ is point-identified and given by $\bpi=\nabla W^*(\bp)$, where $\nabla W^*$ denotes the inverse demand mapping. This motivates the plug-in estimator $\widehat\bpi_n:=\nabla W^*(\widehat\bp_n)$ on the event $\{\widehat\bp_n\in\inte\Delta\}$, and $\widehat\bpi_n:=\bzero$ otherwise, commonly referred to as a demand (or Hotz--Miller) inversion estimator.

The first-order theory in SF implies that consistency of $\widehat\bp_n$ carries over to consistency of $\widehat\bpi_n$ by continuity of $\nabla W^*$ on $\inte\Delta$. Our results strengthen this conclusion. By Theorem~\ref{thm:HM}, Condition \Sp{} implies that $\nabla W^*$ is locally Lipschitz continuous on $\inte\Delta$. Fix a compact $\cK\subseteq\inte\Delta$ with $\bp\in\inte\cK$, and let $L=L(\cK)\in(0,\infty)$ be a Lipschitz constant of $\nabla W^*$ on $\cK$. Since $\widehat\bp_n\in\cK$ with probability approaching one, the estimation error bound
\[
\|\widehat\bpi_n-\bpi\|=\|\nabla W^*(\widehat\bp_n)-\nabla W^*(\bp)\|\leqslant L\cdot\|\widehat\bp_n-\bp\|
\]
holds with probability approaching one. Hence, demand inversion estimators inherit the rate of convergence of the underlying choice probability estimators, with $\widehat\bpi_n-\bpi=O_\Prob(r_n)$ whenever $\widehat\bp_n-\bp=O_\Prob(r_n)$. The constant $L$ depends on how close $\bp$ is to the boundary of $\Delta$ and on the distribution of $\beps$. In the logit model, $\nabla W^*(\bq)=(\log(q_j/q_0))_{j=1}^J$ with $q_0:=1-\sum_{j\geqslant1}q_j$, and, for $\eta\in(0,1/(J+1))$, its smallest Lipschitz constant on $\{\bq\in\inte\Delta;\ \min_{j\in\cJ}q_j\geqslant\eta\}$ lies between $1/\eta$ and $(J+1)/\eta$.\footnote{The Jacobian of $\nabla W^*$ at $\bq$ is $\operatorname{diag}(q_1^{-1},\dots,q_J^{-1})+q_0^{-1}\bone\bone^\top$, whose operator norm is at most $\max_{j\geqslant1}q_j^{-1}+Jq_0^{-1}\leqslant(J+1)/\eta$ on this set, which is convex. Conversely, the set contains points $\bq$ with $q_1=\eta<q_0$, and raising $q_1$ by $s\in(0,q_0-\eta]$ raises $\log(q_1/q_0)$ by at least $\log(1+s/\eta)$, which divided by $s$ tends to $1/\eta$ as $s\downarrow0$.} Small choice probabilities thus amplify estimation error. By symmetry, Condition \Cp{} yields an analogous result in the other direction, as local Lipschitz continuity of $\nabla W$ implies that consistent estimators of systematic utility are mapped to consistent plug-in estimators of choice probabilities with no loss in convergence rate.

\subsection{Demand derivatives and markups}

Demand derivatives determine price elasticities and, through firms' first-order conditions, the markups and marginal costs recovered in empirical industrial organization \citep[e.g.,][]{BLP1995,Nevo2001}. Conditions \Cp{} and \Sp{} bound demand derivatives locally. Under these conditions, $\cP=\nabla W$ is locally Lipschitz continuous and hence, by Rademacher's theorem, differentiable almost everywhere. Fix a compact convex $\cK\subseteq\R^J$, and let $L,\sigma\in(0,\infty)$ be constants such that $\cP$ is $L$-Lipschitz and $\sigma$-strongly monotone on $\cK$ (Theorem~\ref{thm:both} (\ref{both1})). At every $\bv\in\inte\cK$ where $\cP$ is differentiable, its Jacobian $D\cP(\bv)$ satisfies
\[
\sigma\|\bh\|^2\leqslant\langle\bh,D\cP(\bv)\bh\rangle\leqslant L\|\bh\|^2,\qquad\bh\in\R^J.
\]
Own derivatives thus lie in $[\sigma,L]$, and, as raising $v_j$ weakly lowers all other choice probabilities, cross derivatives lie in $[-L,0]$. Moreover, every principal submatrix of $D\cP(\bv)$ is invertible, with inverse bounded by $1/\sigma$ in operator norm.\footnote{For $\bh\in\R^J$ and small $s>0$, $\bv+s\bh\in\cK$, so strong monotonicity and Lipschitz continuity give $\sigma s^2\|\bh\|^2\leqslant\langle s\bh,\cP(\bv+s\bh)-\cP(\bv)\rangle\leqslant Ls^2\|\bh\|^2$. Dividing by $s^2$ and letting $s\downarrow0$ gives the display. Likewise, $\|D\cP(\bv)\bh\|\leqslant L\|\bh\|$, so the operator norm of $D\cP(\bv)$, and hence the absolute value of each entry, is at most $L$. Taking $\bh=\bu_j$ in the display gives $\partial\mathcal{P}_j/\partial v_j=\langle\bu_j,D\cP(\bv)\bu_j\rangle\in[\sigma,L]$. Raising $v_j$ shrinks the set of values of $\beps$ for which $k\neq j$ is optimal, so $\partial\mathcal{P}_k/\partial v_j\leqslant0$. Finally, taking $\bh$ with $h_j=0$ for $j$ outside an index set $B$ in the display shows that the principal submatrix $\mathbf{M}$ for $B$ satisfies $\langle\bz,\mathbf{M}\bz\rangle\geqslant\sigma\|\bz\|^2$, hence $\|\mathbf{M}\bz\|\geqslant\sigma\|\bz\|$ by the Cauchy--Schwarz inequality, for all $\bz\in\R^{|B|}$. So $\mathbf{M}$ is invertible, and $\|\mathbf{M}^{-1}\bw\|\leqslant\|\bw\|/\sigma$ for all $\bw\in\R^{|B|}$.}
These bounds carry over to price responses. Suppose that systematic utilities depend on prices $\bp=(p_1,\dots,p_J)$ as $\pi_j(\bp)=\delta_j-\alpha p_j$ with $\alpha>0$, while the distribution of $\beps$ does not depend on $\bp$. Demand at prices $\bp$ is then $\cP(\bpi(\bp))$, and by the chain rule its Jacobian with respect to $\bp$ is $-\alpha\,D\cP(\bpi(\bp))$. Hence, at prices with $\bpi(\bp)\in\inte\cK$ where $\cP$ is differentiable, own-price derivatives lie in $[-\alpha L,-\alpha\sigma]$ and cross-price derivatives in $[0,\alpha L]$. As $\cP(\cK)$ is a compact subset of $\inte\Delta$, choice probabilities are bounded away from zero on $\cK$, so own- and cross-price elasticities are bounded at such prices. Now consider firms competing in prices, and let $B\subseteq\{1,\dots,J\}$ be the products of one firm, with marginal costs $\mathbf{c}_B$. At an equilibrium $\bp$ with $\bpi(\bp)\in\inte\cK$ at which $\cP$ is differentiable, the firm's Bertrand--Nash first-order conditions, $\partial/\partial p_j\sum_{k\in B}(p_k-c_k)\mathcal{P}_k(\bpi(\bp))=0$ for $j\in B$, read $\cP_B(\bpi(\bp))=\alpha\,D\cP_{BB}(\bpi(\bp))^\top(\bp_B-\mathbf{c}_B)$, where $D\cP_{BB}$ is the principal submatrix of $D\cP$ for $B$. Its transpose satisfies the same bounds, so implied markups $\bp_B-\mathbf{c}_B=\big(\alpha\,D\cP_{BB}(\bpi(\bp))^\top\big)^{-1}\cP_B(\bpi(\bp))$ are well defined, with
\[
\frac{\|\cP_B(\bpi(\bp))\|}{\alpha L}\leqslant\|\bp_B-\mathbf{c}_B\|\leqslant\frac{\|\cP_B(\bpi(\bp))\|}{\alpha\sigma}\leqslant\frac1{\alpha\sigma}.
\]
Markups at such equilibria are thus bounded and bounded away from zero.
 This applies to the specifications in Section~\ref{sec:workhorse}, including random coefficient models in which the price coefficient $\alpha$ is common across consumers. Without Conditions \Cp{} and \Sp{}, the bounds can fail. In Example~\ref{ex:1}, where Condition \Cp{} fails, own derivatives diverge as $v\uparrow0$, and implied markups vanish. In Example~\ref{ex:2}, where Condition \Sp{} fails, own derivatives vanish as $v\uparrow0$, and implied markups diverge.

\section{Conclusion}\label{sec:conclusion}

This paper develops a higher-order theory of additive random utility models by strengthening the classical Williams--Daly--Zachary and Hotz--Miller results through tools from convex analysis. By introducing Conditions \Cp{} and \Sp, we characterize when the demand mapping and its inverse are single-valued, locally Lipschitz continuous and locally strongly monotone. These properties yield a locally bi-Lipschitz bijection between systematic utilities and choice probabilities, with precise convex-analytic counterparts in the surplus function and its conjugate.

Under the strengthened conditions, demand inversion estimators of systematic utility inherit the rate of convergence of the underlying choice probability estimators, and not just their consistency.  
In a model of Bertrand--Nash price competition in which prices lower systematic utilities at a common rate and leave the distribution of the random utility components unchanged, the conditions also bound demand derivatives locally. Where demand is differentiable, price elasticities are then bounded, and the markups implied by the first-order conditions are bounded and bounded away from zero.

\clearpage
\appendix

\section{Preliminaries: convex analysis}\label{app:convex}
\setcounter{equation}{0}
\renewcommand{\theequation}{A.\arabic{equation}}
\renewcommand{\theHequation}{A.\arabic{equation}}

For easy reference, adapting the similar section in SF, we here gather some key definitions and results from convex analysis. We by and large adopt the terminology and notation of \citet{Rockafellar1970}.

A function $f:\R^m\to[-\infty,+\infty]$ is \emph{proper} if it is nowhere $-\infty$ and not identically $+\infty$. It is \emph{finite} if it is nowhere $\pm\infty$. A proper function is \emph{convex} if
\begin{equation}\label{eq:A1}
f((1-\lambda)\bx+\lambda\by)\leqslant(1-\lambda)f(\bx)+\lambda f(\by),
\end{equation}
for every $\bx$ and $\by$ in $\R^m$ and every $\lambda\in[0,1]$. It is \emph{strictly convex} if the inequality in \eqref{eq:A1} is strict whenever $\bx\neq\by$ are in $\dom f$ and $\lambda\in(0,1)$. Its \emph{effective domain} is the convex subset of $\R^m$ where $f$ is not $+\infty$,
\[
\dom f:=\{\bx\in\R^m;\ f(\bx)<+\infty\}.
\]
A vector $\bx^*$ in $\R^m$ is called a \emph{subgradient} of a convex function $f$ at a point $\bx$ if it satisfies the \emph{subgradient inequality}
\[
f(\bz)\geqslant f(\bx)+\langle\bx^*,\bz-\bx\rangle\quad\text{for all }\bz\in\R^m.
\]
The collection of subgradients of $f$ at $\bx$ is called the \emph{subdifferential} of $f$ at $\bx$ and is denoted $\partial f(\bx)$. The induced correspondence $\partial f:\R^m\rightrightarrows\R^m$ is called the subdifferential of $f$. The set $\partial f(\bx)$ may be empty. If $\partial f(\bx)$ is nonempty, $f$ is said to be \emph{subdifferentiable} at $\bx$. The domain of $\partial f$ is the set of points where $f$ is subdifferentiable,
\[
\dom\partial f:=\{\bx\in\R^m;\ \partial f(\bx)\neq\emptyset\}.
\]
Unlike the effective domain of a convex function, the domain of its subdifferential can be nonconvex. A finite convex function is everywhere subdifferentiable, but not necessarily differentiable. If $f$ is in fact differentiable at a point $\bx$, then $\partial f(\bx)$ consists of the single vector given by the gradient $\nabla f(\bx)$ of $f$ at $\bx$. Conversely, if $\partial f(\bx)$ is the singleton $\{\bx^*\}$, then $f$ is differentiable at $\bx$ with $\nabla f(\bx)=\bx^*$. The notion of subdifferentiability therefore extends the notion of differentiability for convex functions.

Subdifferentiability is closely connected to the notion of monotonicity in the sense of Definition~\ref{def:lsm}. As seen from the subgradient inequality, the subdifferential $\partial f:\R^m\rightrightarrows\R^m$ of a proper convex function $f$ is monotone,\footnote{In fact, the subgradient inequality shows that such a subdifferential is \emph{cyclically} monotone, which is a stronger notion than monotonicity---see \citet[pp.~238--240]{Rockafellar1970}.} and strictly monotone if and only if $f$ is almost strictly convex (defined below).

Given a convex function $f$, its \emph{convex} (or \emph{Fenchel}) \emph{conjugate} $f^*$ is defined by
\[
f^*(\bx^*):=\sup_{\bx\in\R^m}\{\langle\bx,\bx^*\rangle-f(\bx)\},\qquad\bx^*\in\R^m.
\]
The convex conjugate $f^*$ is itself convex, and proper if $f$ is proper. The subdifferential $\partial f^*:\R^m\rightrightarrows\R^m$ of the convex conjugate $f^*$ of a closed proper convex function $f$ admits the variational characterization
\begin{equation}\label{eq:A2}
\partial f^*(\bx^*)=\argmax_{\bx\in\R^m}\{\langle\bx,\bx^*\rangle-f(\bx)\}.
\end{equation}
The \emph{inverse} of $\brho:\R^m\rightrightarrows\R^m$ is the correspondence $\brho^{-1}:\R^m\rightrightarrows\R^m$ given by
\[
\brho^{-1}(\by):=\{\bx\in\R^m;\ \by\in\brho(\bx)\}.
\]
Subdifferentials of proper, closed conjugate pairs are inverse to each other in the correspondence sense, i.e., $\bx\in\partial f^*(\bx^*)$ if and only if $\bx^*\in\partial f(\bx)$.

A proper convex function $f$ is \emph{almost differentiable} if it satisfies the following three conditions:
\begin{enumerate}
\item $\inte(\dom f)$ is nonempty.
\item $f$ is differentiable throughout $\inte(\dom f)$.
\item $\partial f(\bx)=\emptyset$ for all points $\bx\in\dom f\setminus\inte(\dom f)$.
\end{enumerate}
The dual notion to almost differentiability is \emph{almost strict convexity}. A proper convex function $f$ is almost strictly convex if it is strictly convex on every convex subset of $\dom\partial f$.\footnote{For closed functions, these notions coincide with what \citet[Section 26]{Rockafellar1970} calls \emph{essentially smooth} and \emph{essentially strictly convex}, respectively. Like SF, we use the two terms of \citet[Theorem 11.13]{RockafellarWets2009}.} A closed proper convex function $f$ is almost differentiable if and only if its conjugate $f^*$ is almost strictly convex, and $f^*$ is almost differentiable if and only if $f$ is almost strictly convex \citep[Theorem 11.13]{RockafellarWets2009}.

\section{Proofs}\label{app:proofs}
\setcounter{equation}{0}
\renewcommand{\theequation}{B.\arabic{equation}}
\renewcommand{\theHequation}{B.\arabic{equation}}
\setcounter{proposition}{0}
\renewcommand{\theproposition}{B.\arabic{proposition}}
\renewcommand{\theHproposition}{B.\arabic{proposition}}
\setcounter{lemma}{0}
\renewcommand{\thelemma}{B.\arabic{lemma}}
\renewcommand{\theHlemma}{B.\arabic{lemma}}

This appendix proves the results of Sections~\ref{sec:first} and~\ref{sec:higher}. After establishing some notation, we collect the supporting statements and then prove the main results.

In the following sections, we denote for any $\bp\in\Delta\subseteq\R^J_+$ the probability assigned to alternative $0\in\cJ$ by $p_0:=1-\sum_{j=1}^Jp_j$. Furthermore, we write $B(\bx,r)$ for the closed ball of radius $r>0$ centered at $\bx\in\R^J$. We will use $\lambda$ to denote the Lebesgue measure on $\R^J$. Finally, we denote by $C^j_\bv$ the values in utility space that are compatible with alternative $j\in\{1,2,\dots,J\}$ being optimal given a baseline utility of $\bv$, i.e.,
\[
C^j_\bv:=\{\bt\in\R^J;\ t_j\geqslant-v_j,\ t_j-t_i\geqslant v_i-v_j\text{ for every }i\in\{1,2,\dots,J\}\}.
\]
Accordingly, the values compatible with the optimality of alternative 0 can be identified as
\[
C^0_\bv:=\cl\big(\R^J\setminus\big(\cup_{j=1}^JC^j_\bv\big)\big).
\]
As a result, $\inte C^j_\bv$ corresponds to the set of values making $j\in\cJ$ the sole optimal choice. 

\subsection{Supporting statements and proofs thereof}

In this section, we first establish the equivalence of the versions of Conditions \Cc{} and \Sc{} stated in this paper to their original formulations in SF, along with a few additional helpful characterizations (Propositions~\ref{prop:B1} and~\ref{prop:B2}). We then set out to prove alternative characterizations of Conditions \Cp{} and \Sp{} (Proposition~\ref{prop:B3}). Finally, we give a flow decomposition used in the proof of Theorem~\ref{thm:HM} (Lemma~\ref{lem:flow}).

\begin{lemma}\label{lem:B1}
Fix $\bt\in\R^J$. Then $|\cA(\bt)|>1$ if and only if
\[
\max_{j\in\cA(\bt)}\langle\bh,\bu_j\rangle>\min_{j\in\cA(\bt)}\langle\bh,\bu_j\rangle\quad\text{for some }\bh\in\R^J.
\]
\end{lemma}

\begin{proof}
($\Leftarrow$) If the displayed maximum and minimum differ for some $\bh$, then $\cA(\bt)$ must have more than one element. ($\Rightarrow$) Conversely, if $|\cA(\bt)|>1$, then there are two distinct elements $j^*,k^*\in\cA(\bt)$. We can assume $j^*\neq0$ without loss of generality, since $j^*,k^*$ cannot both be zero. Let $\bh=\bu_{j^*}$ and observe that
\[
\max_{j\in\cA(\bt)}\langle\bh,\bu_j\rangle=\langle\bu_{j^*},\bu_{j^*}\rangle=1>0=\langle\bu_{j^*},\bu_{k^*}\rangle=\min_{j\in\cA(\bt)}\langle\bh,\bu_j\rangle.\qedhere
\]
\end{proof}

In the following, we denote by $\bA_j, j\in \mathcal{J}\setminus\{0\}$, the $J\times J$ matrix given by $(\bA_j)_{ik}=-1$ if $k=j$, $(\bA_j)_{ik}=1$ if $i=k\neq j$ and zero elsewhere, so that $(\bA_j\bt)_i=t_i-t_j$ for $i\neq j$ and $(\bA_j\bt)_j=-t_j$. Thus $\bA_j$ expresses utilities relative to alternative $j$, with coordinate $j$ taking the role of alternative 0, and $\bA_j^{-1}=\bA_j$ for every $j\geqslant1$.

\begin{proposition}[Equivalences of Condition \Cc{}]\label{prop:B1}
The following are equivalent:
\begin{enumerate}
\item\label{B1i1} $\Prob(|\cA(\bv+\beps)|>1)=0$ for every $\bv\in\R^J$;
\item\label{B1i2} The CDF of the transformed variable $\bA_j\beps$ is continuous for every $j\geqslant1$;
\item\label{B1i3} $\Prob\big(\max_{j\in\cA(\bv+\beps)}\langle\bh,\bu_j\rangle>\min_{j\in\cA(\bv+\beps)}\langle\bh,\bu_j\rangle\big)=0$ for every $\bv,\bh\in\R^J$;
\item\label{B1i4} $\cP$ is continuous with respect to the Hausdorff distance.
\end{enumerate}
\end{proposition}

\begin{proof}
The proof is organized as follows: Step 1 proves the equivalence of Items~\ref{B1i1} and~\ref{B1i3}, Step 2 proves the equivalence of Items~\ref{B1i1} and~\ref{B1i2}, and Step 3 proves the equivalence of Items~\ref{B1i3} and~\ref{B1i4}.

\textbf{Step 1:} Fix $\bv\in\R^J$. Lemma~\ref{lem:B1} gives us the event equality
\begin{equation}\label{eq:B1}
\{|\cA(\bv+\beps)|>1\}=\Big\{\max_{j\in\cA(\bv+\beps)}\langle\bh,\bu_j\rangle>\min_{j\in\cA(\bv+\beps)}\langle\bh,\bu_j\rangle\text{ for some }\bh\in\R^J\Big\},
\end{equation}
from which the equivalence between Items~\ref{B1i1} and~\ref{B1i3} follows.

\textbf{Step 2:} As in Footnote~\ref{fn:cdf}, $F_{\bA_j\beps}(-\bv)=\Prob(0\in\cA(\bv+\bA_j\beps))$, and continuity at $-\bv\in\R^J$ is equivalent to alternative 0 tying with another alternative with probability zero,
\[
\Prob(\{0\}\subsetneq\cA(\bv+\bA_j\beps))=0.
\]
Since $0\in \cA(\bt)$ if and only if $j\in \cA(\bA_j\bt)$, and $i\in \cA(\bt)$ if and only if $i\in \cA(\bA_j\bt)$ for each $i\notin\{0,j\}$, we have the set equality
\[
\{\bt\in\R^J;\ \{0\}\subsetneq\cA(\bv+\bA_j\bt)\}=\{\bt\in\R^J;\ \{j\}\subsetneq\cA(\bA_j\bv+\bt)\}.
\]
As $\{\bt\in\R^J;\ |\cA(\bv+\bt)|>1\}=\bigcup_{j=1}^J\{\bt\in\R^J;\ \{j\}\subsetneq\cA(\bv+\bt)\}$ and $\bt \mapsto \bA_j\bt$ is a bijection, Item~\ref{B1i1} holds if and only if $\Prob(\{0\}\subsetneq\cA(\bv+\bA_j\beps))=0$ for every $\bv\in\R^J$ and $j\geqslant1$, which is Item~\ref{B1i2}.

\textbf{Step 3:} \citet[Theorem 4]{SF2022} establish that Item~\ref{B1i3} is equivalent to $\cP$ being single-valued and equal to the gradient of a finite convex function, in which case $\cP$ is continuous and hence Hausdorff continuous. Conversely, note that Hausdorff continuity of $\cP$ is equivalent to joint upper- and lower hemicontinuity by \citet[Theorem 17.15]{AliprantisBorder2006} and \citet[Theorem 24.4]{Rockafellar1970}. Furthermore, \citet[Theorem 1]{SF2022} and \citet[Theorem 17.11]{AliprantisBorder2006} imply that $\cP$ is automatically upper hemicontinuous. Thus, it suffices to show that whenever $\bp,\bq\in\cP(\bv)$ with $\bp\neq\bq$, lower hemicontinuity of $\cP$ fails at $\bv\in\R^J$. That is, we must show that there exists an open set $O\subseteq\R^J$ such that $\cP(\bv)\cap O\neq\emptyset$, but for which every $\delta\in(0,\infty)$ admits a point $\bw\in B(\bv,\delta)$ with $\cP(\bw)\cap O=\emptyset$. To do this, fix a coordinate $j\geqslant1$ for which $p_j\neq q_j$. Then, monotonicity of $\cP=\partial W$ \citep[Theorem 1]{SF2022} implies that every $\by\in\cP(\bv+c\cdot\bu_j)$ has $y_j\geqslant\max\{p_j,q_j\}$ for every $c>0$. Consider the open set
\[
O:=\bigtimes_{i=1}^{j-1}(-1,2)\times(-1,\max\{p_j,q_j\})\times\bigtimes_{i=j+1}^J(-1,2),
\]
where the open interval $(-1,2)$ contains $[0,1]$, so that $O$ only restricts coordinate $j$ of vectors in $\Delta$. Then $\cP(\bv)\cap O$ contains whichever of $\bp$ and $\bq$ has the smaller coordinate $j$, but $\cP(\bv+c\cdot\bu_j)\cap O=\emptyset$ for every $c>0$. This rules out lower hemicontinuity of $\cP$ at $\bv$, establishing the final equivalence and concluding the proof.
\end{proof}

The following lemma is used in Lemma~\ref{lem:B3} and Propositions~\ref{prop:B2} and~\ref{prop:B3}.

\begin{lemma}\label{lem:B2}
Fix $\bt\in\R^J$ and $\bh\in\R^J\setminus\{\bzero\}$. Then $\cA(\bt)\cap\cA(\bt+\bh)\neq\emptyset$ if and only if
\begin{equation}\label{eq:B2}
\max_{j\in\cJ}\langle\bt+\bh,\bu_j\rangle=\max_{j\in\cJ}\langle\bt,\bu_j\rangle+\max_{j\in\cA(\bt)}\langle\bh,\bu_j\rangle.
\end{equation}
In this case, $\cA(\bt+s\bh)$ is the same set for all $s\in(0,1)$.
\end{lemma}

\begin{proof}
Define a finite convex function on $\R^J$ by $f(\cdot):=\max_{j\in\cJ}\langle\cdot,\bu_j\rangle$. Then by calculation
\[
\partial f(\bt)=\conv\Big(\{\bu_j\}_{j\in\cA(\bt)}\Big).
\]
Hence $\sup_{\bt^*\in\partial f(\bt)}\langle\bt^*,\bh\rangle=\max_{j\in\cA(\bt)}\langle\bh,\bu_j\rangle$ for $\bh\in\R^J$.
Motivated by \eqref{eq:B2}, define
\begin{equation}\label{eq:B3}
g(\bt,\bh):=\max_{j\in\cJ}\langle\bt+\bh,\bu_j\rangle-\max_{j\in\cJ}\langle\bt,\bu_j\rangle-\max_{j\in\cA(\bt)}\langle\bh,\bu_j\rangle,
\end{equation}
and note that
\[
g(\bt,\bh)=f(\bt+\bh)-f(\bt)-\sup_{\bt^*\in\partial f(\bt)}\langle\bt^*,\bh\rangle\geqslant0,
\]
where the inequality follows by the convexity of $f$ and the subgradient inequality.\\
($\Rightarrow$) Suppose that $\cA(\bt)\cap\cA(\bt+\bh)\neq\emptyset$, and fix an index $j^*$ in the intersection. By definition of the argmax,
\[
g(\bt,\bh)=\langle\bt+\bh,\bu_{j^*}\rangle-\langle\bt,\bu_{j^*}\rangle-\max_{j\in\cA(\bt)}\langle\bh,\bu_j\rangle=\langle\bh,\bu_{j^*}\rangle-\max_{j\in\cA(\bt)}\langle\bh,\bu_j\rangle\leqslant0,
\]
where the inequality follows since $j^*\in\cA(\bt)$. Altogether, we have $g(\bt,\bh)=0$.\\
($\Leftarrow$) For the other direction, let
\[
j^{**}\in\argmax_{j\in\cA(\bt)}\langle\bh,\bu_j\rangle,
\]
so that, in particular, $j^{**}\in\cA(\bt)$. Then we observe that
\[
g(\bt,\bh)=\max_{j\in\cJ}\langle\bt+\bh,\bu_j\rangle-\langle\bt,\bu_{j^{**}}\rangle-\langle\bh,\bu_{j^{**}}\rangle=\max_{j\in\cJ}\langle\bt+\bh,\bu_j\rangle-\langle\bt+\bh,\bu_{j^{**}}\rangle.
\]
Then $g(\bt,\bh)=0$ implies that $\max_{j\in\cJ}\langle\bt+\bh,\bu_j\rangle=\langle\bt+\bh,\bu_{j^{**}}\rangle$. It follows that $j^{**}\in\cA(\bt+\bh)$, which shows that $\cA(\bt)\cap\cA(\bt+\bh)\neq\emptyset$.

For the final claim, let $k\in\cA(\bt)\cap\cA(\bt+\bh)$, and let $M(s):=\max_{j\in\cJ}\langle\bt+s\bh,\bu_j\rangle$ be the maximal utility along the segment, $s\in[0,1]$. As a maximum of affine functions, $M$ is convex, so $M(s)\leqslant(1-s)M(0)+sM(1)=\langle\bt+s\bh,\bu_k\rangle\leqslant M(s)$, where the equality uses $k\in\cA(\bt)\cap\cA(\bt+\bh)$. Hence $M(s)=\langle\bt+s\bh,\bu_k\rangle$ is affine on $[0,1]$. For each $j\in\cJ$, the difference $\langle\bt+s\bh,\bu_j\rangle-M(s)$ is thus affine and nonpositive on $[0,1]$, so it vanishes at some $s\in(0,1)$ only if it vanishes on all of $[0,1]$. As $j\in\cA(\bt+s\bh)$ if and only if this difference vanishes at $s$, the set $\cA(\bt+s\bh)$ is the same for all $s\in(0,1)$.
\end{proof}

\begin{lemma}\label{lem:B3}
The following are equivalent:
\begin{enumerate}
\item\label{lB3i1} For every $\bv\in\R^J$ and $\bh\in\R^J\setminus\{\bzero\}$ we have that $d_H(\cP(\bv),\cP(\bv+\bh))>0$;
\item\label{lB3i2} For every $\bv\in\R^J$ and $\bh\in\R^J\setminus\{\bzero\}$ we have that $\cP(\bv)$ and $\cP(\bv+\bh)$ are disjoint.
\end{enumerate}
\end{lemma}

\begin{proof}
(Item~\ref{lB3i2} $\implies$ Item~\ref{lB3i1}): By \citet[Theorem 1]{SF2022} and \citet[Theorem 24.7]{Rockafellar1970}, $\cP(\bv)$ is a compact subset of $\R^J$ for each $\bv\in\R^J$, so disjointness implies $d(\cP(\bv),\cP(\bv+\bh))>0$. As $d(A,B)\leqslant d_H(A,B)$ for every pair of subsets $A,B\subseteq\R^J$, we get the first implication.\\
(Item~\ref{lB3i1} $\implies$ Item~\ref{lB3i2}): Suppose that $\bp\in\cP(\bv)\cap\cP(\bv+\bh)$ for some $\bh\neq\bzero$. As $\cP=\partial W$ \citep[Theorem 1]{SF2022}, the subgradient inequalities $W(\bv+\bh)\geqslant W(\bv)+\langle\bp,\bh\rangle$ at $\bv$ and $W(\bv)\geqslant W(\bv+\bh)-\langle\bp,\bh\rangle$ at $\bv+\bh$ give $W(\bv+\bh)=W(\bv)+\langle\bp,\bh\rangle$. Write $\bp=\E[\bxi(\bv,\beps)]$ for a choice rule $\bxi$. Almost surely, $\langle\bxi(\bv,\beps),\bh\rangle$ is a convex combination of $\{\langle\bh,\bu_j\rangle\}_{j\in\cA(\bv+\beps)}$, hence at most their maximum, so $\langle\bp,\bh\rangle\leqslant\E[\max_{j\in\cA(\bv+\beps)}\langle\bh,\bu_j\rangle]$. With $g$ as in \eqref{eq:B3}, it follows that
\[
\E[g(\bv+\beps,\bh)]=W(\bv+\bh)-W(\bv)-\E\Big[\max_{j\in\cA(\bv+\beps)}\langle\bh,\bu_j\rangle\Big]\leqslant0.
\]
As $g\geqslant0$, $g(\bv+\beps,\bh)=0$ almost surely, and Lemma~\ref{lem:B2} gives $\Prob(\cA(\bv+\beps)\cap\cA(\bv+\bh+\beps)=\emptyset)=0$. By the final claim of Lemma~\ref{lem:B2},
\[
\{\bt\in\R^J;\ \cA\big(\bv+\tfrac14\bh+\bt\big)\neq\cA\big(\bv+\tfrac34\bh+\bt\big)\}\subseteq\{\bt\in\R^J;\ \cA(\bv+\bt)\cap\cA(\bv+\bh+\bt)=\emptyset\},
\]
so $\cA(\bv+\frac14\bh+\beps)=\cA(\bv+\frac34\bh+\beps)$ almost surely. The constraints defining $\cP(\bv+\frac14\bh)$ and $\cP(\bv+\frac34\bh)$ therefore coincide almost surely, so $\cP(\bv+\frac14\bh)=\cP(\bv+\frac34\bh)$ and $d_H(\cP(\bv+\frac14\bh),\cP(\bv+\frac34\bh))=0$. This contradicts Item~\ref{lB3i1}.
\end{proof}

\begin{proposition}[Equivalences of Condition \Sc{}]\label{prop:B2}
The following are equivalent:
\begin{enumerate}
\item\label{B2i1} For every $\bv\in\R^J$ and $\bh\in\R^J\setminus\{\bzero\}$ we have that
\[
\Prob(\cA(\bv+\beps)\cap\cA(\bv+\bh+\beps)=\emptyset)>0;
\]
\item\label{B2i2} For every $\bv\in\R^J$ and $\bh\in\R^J\setminus\{\bzero\}$ we have that
\[
\Prob\Big(\max_{j\in\cJ}\langle\bv+\bh+\beps,\bu_j\rangle>\max_{j\in\cJ}\langle\bv+\beps,\bu_j\rangle+\max_{j\in\cA(\bv+\beps)}\langle\bh,\bu_j\rangle\Big)>0;
\]
\item\label{B2i3} For every $\bv\in\R^J$ and $\bh\in\R^J\setminus\{\bzero\}$ we have that
\[
d_H(\cP(\bv),\cP(\bv+\bh))>0.
\]
\end{enumerate}
\end{proposition}

\begin{proof}
Lemma~\ref{lem:B2} gives us the event equality
\[
\{\cA(\bv+\beps)\cap\cA(\bv+\bh+\beps)\neq\emptyset\}=\{g(\bv+\beps,\bh)=0\},
\]
where $g(\bt,\bh)$ is defined in \eqref{eq:B3}. As argued in the proof of Lemma~\ref{lem:B2}, $g(\bt,\bh)$ is everywhere nonnegative. Hence,
\[
\{\cA(\bv+\beps)\cap\cA(\bv+\bh+\beps)=\emptyset\}=\{g(\bv+\beps,\bh)>0\},
\]
from which the claimed equivalence of Items~\ref{B2i1} and~\ref{B2i2} follows. That Item~\ref{B2i2} is equivalent to Item~\ref{B2i3} follows immediately from Lemma~\ref{lem:B3} and the fact that single-valuedness of $\cP^{-1}$ is equivalent to Item~\ref{B2i2} by \citet[Theorem 5]{SF2022}.
\end{proof}

\begin{proposition}\label{prop:B3}
The following hold for Conditions \Cp{} and \Sp:
\begin{enumerate}
\item\label{B3i1} Condition \Cp{} is equivalent to having for each compact $\cK\subseteq\R^J$ a $\sigma\in(0,\infty)$ such that
\[
\bv,\bv'\in\cK\implies\Prob(\cA(\bv+\beps)\neq\cA(\bv'+\beps))\leqslant\sigma\cdot\|\bv-\bv'\|;
\]
\item\label{B3i2} Condition \Sp{} is equivalent to having for each compact $\cK\subseteq\R^J$ a $\sigma\in(0,\infty)$ such that
\[
\bv,\bv'\in\cK\implies\Prob(\cA(\bv+\beps)\neq\cA(\bv'+\beps))\geqslant\sigma\cdot\|\bv-\bv'\|.
\]
\end{enumerate}
\end{proposition}

\begin{proof}
Let $\bv,\bv'\in\R^J$ and $\bh:=\bv'-\bv$. Since argmax sets are nonempty,
\[
\{\bt\in\R^J;\ \cA(\bv+\bt)\cap\cA(\bv'+\bt)=\emptyset\}\subseteq\{\bt\in\R^J;\ \cA(\bv+\bt)\neq\cA(\bv'+\bt)\}.
\]
Hence the bound in Item~\ref{B3i1} implies Condition \Cp, and Condition \Sp{} implies the bound in Item~\ref{B3i2}. For the converses, the final claim of Lemma~\ref{lem:B2}, applied to the segments from $\bv-\bh$ to $\bv'+\bh$ and from $\bv$ to $\bv'$, gives
\begin{align*}
\{\bt;\ \cA(\bv+\bt)\neq\cA(\bv'+\bt)\}&\subseteq\{\bt;\ \cA(\bv-\bh+\bt)\cap\cA(\bv'+\bh+\bt)=\emptyset\},\\
\{\bt;\ \cA\big(\bv+\tfrac14\bh+\bt\big)\neq\cA\big(\bv+\tfrac34\bh+\bt\big)\}&\subseteq\{\bt;\ \cA(\bv+\bt)\cap\cA(\bv'+\bt)=\emptyset\}.
\end{align*}
Let $\cK\subseteq\R^J$ be compact, and let $\cK_C:=\{2\bx-\by;\ \bx,\by\in\cK\}$ and $\cK_S:=\{s\bx+(1-s)\by;\ \bx,\by\in\cK,\ s\in[0,1]\}$. If Condition \Cp{} holds on $\cK_C$ with constant $\sigma$, the first inclusion gives, for $\bv,\bv'\in\cK$, $\Prob(\cA(\bv+\beps)\neq\cA(\bv'+\beps))\leqslant\sigma\|3\bh\|=3\sigma\|\bv-\bv'\|$, as $\bv-\bh=2\bv-\bv'$ and $\bv'+\bh=2\bv'-\bv$ lie in $\cK_C$. If the bound in Item~\ref{B3i2} holds on $\cK_S$ with constant $\sigma$, the second inclusion gives $\Prob(\cA(\bv+\beps)\cap\cA(\bv'+\beps)=\emptyset)\geqslant\sigma\|\tfrac12\bh\|=\tfrac\sigma2\|\bv-\bv'\|$.
\end{proof}

\begin{lemma}[Flow decomposition]\label{lem:flow}
Let $\bv,\bv'\in\R^J$, write $\bh:=\bv'-\bv$ with the convention $h_0:=0$, and define $a(\bt):=\min_{j\in\cA(\bv'+\bt)}h_j$ and $b(\bt):=\max_{j\in\cA(\bv+\bt)}h_j$ for $\bt\in\R^J$.
\begin{enumerate}
\item\label{fl1} $a(\bt)\geqslant b(\bt)$, with strict inequality if and only if $\cA(\bv+\bt)\cap\cA(\bv'+\bt)=\emptyset$.
\item\label{fl2} $\langle\by'-\by,\bh\rangle\geqslant\E[a(\beps)-b(\beps)]$ for all $\by\in\cP(\bv)$ and $\by'\in\cP(\bv')$.
\item\label{fl3} Let $c_1<\dots<c_m$ be the distinct values among $h_0,h_1,\dots,h_J$, and let $\bv^{(k)}:=\bv+\big(\min\{h_j,c_k\}-\min\{0,c_k\}\big)_{j=1}^J$ for $k=1,\dots,m$. Then $\bv^{(1)}=\bv$, $\bv^{(m)}=\bv'$, $\|\bv^{(k)}-\bv\|_\infty\leqslant\|\bh\|_\infty$, $\|\bv^{(k+1)}-\bv^{(k)}\|\geqslant c_{k+1}-c_k$, and
\[
\E[a(\beps)-b(\beps)]\geqslant\sum_{k=1}^{m-1}(c_{k+1}-c_k)\,\Prob\big(\cA(\bv^{(k)}+\beps)\cap\cA(\bv^{(k+1)}+\beps)=\emptyset\big).
\]
\end{enumerate}
\end{lemma}

\begin{proof}
Fix $\bt$ and write $U_j:=v_j+t_j$ and $U'_j:=U_j+h_j$, with $U_0=U_0'=0$, for the utility levels at $\bv$ and $\bv'$.

Item~\ref{fl1}. For $i\in\cA(\bv+\bt)$ and $j\in\cA(\bv'+\bt)$ we have $U_i\geqslant U_j$ and $U'_j\geqslant U'_i$, so $h_j-h_i=(U'_j-U'_i)+(U_i-U_j)\geqslant U_i-U_j\geqslant0$. Hence $a\geqslant b$. If the two argmax sets are disjoint, $h_j=h_i$ would force $U_j=U_i$, that is, $j\in\cA(\bv+\bt)$. So $h_j>h_i$ for all such pairs, and $a>b$. Conversely, an index $k$ in both sets gives $a\leqslant h_k\leqslant b$.

Item~\ref{fl2}. Let $\bxi$ and $\bxi'$ be choice rules with $\by=\E[\bxi(\bv,\beps)]$ and $\by'=\E[\bxi'(\bv',\beps)]$. Since $\bu_0=\bzero$ and $h_0=0$, $\langle\bxi(\bv,\beps),\bh\rangle$ is almost surely a convex combination of $\{h_j\}_{j\in\cA(\bv+\beps)}$, hence at most $b(\beps)$. Likewise, $\langle\bxi'(\bv',\beps),\bh\rangle\geqslant a(\beps)$ almost surely. Integration over $\beps$ preserves these inequalities, which gives the claim.

Item~\ref{fl3}. As $a$ and $b$ take values in $\{c_1,\dots,c_m\}$,
\[
a-b=\sum_{k=1}^{m-1}(c_{k+1}-c_k)\,\mathbf 1_{G_k},\qquad G_k:=\{\bt;\ \cA(\bv+\bt)\subseteq L_k,\ \cA(\bv'+\bt)\subseteq H_k\},
\]
where $L_k:=\{j\in\cJ;\ h_j\leqslant c_k\}$ and $H_k:=\cJ\setminus L_k$. It therefore suffices to show that $\{\bt;\ \cA(\bv^{(k)}+\bt)\cap\cA(\bv^{(k+1)}+\bt)=\emptyset\}\subseteq G_k$ for each $k$. To this end, note that, up to a constant common to all alternatives, the utility levels at $\bv^{(k)}$ are $U_j+\min\{h_j,c_k\}$, that is, $U_j+h_j$ for $j\in L_k$ and $U_j+c_k$ for $j\in H_k$. So $\bv^{(k+1)}$ arises from $\bv^{(k)}$ by raising every $j\in H_k$ by $c_{k+1}-c_k$. Let $\bt$ satisfy $\cA(\bv^{(k)}+\bt)\cap\cA(\bv^{(k+1)}+\bt)=\emptyset$. Raising $H_k$ keeps optimal members of $H_k$ optimal, and an optimal member of $L_k$ at $\bv^{(k+1)}$ was optimal at $\bv^{(k)}$. Disjointness therefore forces $\cA(\bv^{(k)}+\bt)\subseteq L_k$ and $\cA(\bv^{(k+1)}+\bt)\subseteq H_k$. Up to the constant $c_k$, the levels at $\bv$ arise from those at $\bv^{(k)}$ by raising each $j\in L_k$ by $c_k-h_j\geqslant0$. This preserves the strict inequality $\max_{L_k}>\max_{H_k}$, so $\cA(\bv+\bt)\subseteq L_k$. Likewise, the levels at $\bv'$ arise from those at $\bv^{(k+1)}$ by raising each $j\in H_k$ by $h_j-c_{k+1}\geqslant0$, so $\cA(\bv'+\bt)\subseteq H_k$. Hence $\bt\in G_k$, and $\Prob(\beps\in G_k)\geqslant\Prob(\cA(\bv^{(k)}+\beps)\cap\cA(\bv^{(k+1)}+\beps)=\emptyset)$. Integrating the display over $\beps$ gives the bound.

The remaining claims are direct. $c_1\leqslant\min\{0,h_j\}$ gives $\bv^{(1)}=\bv$, and $c_m\geqslant\max\{0,h_j\}$ gives $\bv^{(m)}=\bv'$. Moreover $|\min\{h_j,c_k\}-\min\{0,c_k\}|\leqslant|h_j|$. Finally, $\bv^{(k+1)}-\bv^{(k)}$ equals $c_{k+1}-c_k$ on the coordinates $j\geqslant1$ in $H_k$ (and $0$ elsewhere) if $0\in L_k$, and $-(c_{k+1}-c_k)$ on the coordinates $j\geqslant1$ in $L_k$ if $0\in H_k$. In either case some coordinate is nonzero.
\end{proof}

\subsection{Proofs of main results}

\begin{proofof}{Theorem~\ref{thm:WDZ}}
\citet[Theorem 1]{SF2022} show that $W$ is finite (hence proper) convex and continuous (hence lower semicontinuous) with $\dom\partial W=\R^J$ $(=\dom W)$ and $\partial W=\cP$. Assuming Condition \Cp, \citet[Theorem 4]{SF2022} together with the implication \Cp{} $\implies$ \Cc, which we prove at the beginning of Step 1, establish that $W$ is (everywhere) differentiable with $\cP$ reducing to the gradient mapping $\nabla W$.\\
The proof is organized as follows: Step 1 proves the equivalence of Condition \Cp{} with Item~\ref{wdz1}, Step 2 proves the equivalence of Items~\ref{wdz1} and~\ref{wdz3}, Step 3 proves the equivalence of Items~\ref{wdz2} through~\ref{wdz4}, and Step 4 proves the equivalence of Items~\ref{wdz1} and~\ref{wdz5}.

\textbf{Step 1:} We first show that Condition \Cp{} implies Condition \Cc{}. Let $\bv\in\R^J$, and let $\bt$ satisfy $|\cA(\bv+\bt)|>1$. Pick $j\in\cA(\bv+\bt)$ with $j\geqslant1$ and $k\in\cA(\bv+\bt)\setminus\{j\}$. For $\delta>0$, $\cA(\bv+\delta\bu_j+\bt)=\{j\}$, while $j\notin\cA(\bv-\delta\bu_j+\bt)$, because $j$ falls below $k$. Hence
\[
\{\bt\in\R^J;\ |\cA(\bv+\bt)|>1\}\subseteq\bigcup_{j=1}^J\{\bt\in\R^J;\ \cA(\bv+\delta\bu_j+\bt)\cap\cA(\bv-\delta\bu_j+\bt)=\emptyset\},
\]
and Condition \Cp{} on $B(\bv,1)$ gives $\Prob(|\cA(\bv+\beps)|>1)\leqslant2J\sigma\delta$ for $\delta\leqslant1$. Letting $\delta\to0$ gives Condition \Cc{}.

We proceed to prove equivalence of Condition \Cp{} with single-valuedness and local Lipschitz continuity of $\cP$, i.e., the existence of a constant $\sigma=\sigma(\cK)\in(0,\infty)$ for $\cK\subseteq\R^J$ compact such that
\[
\big|\cP_j(\bv)-\cP_j(\bv')\big|\leqslant\sigma\cdot\|\bv-\bv'\|\quad\text{whenever}\quad\bv,\bv'\in\cK,\ j\in\{1,2,\dots,J\}.
\]
As Condition \Cc{} holds, $\cP_j(\bv)=\Prob(\beps\in C^j_\bv)$ \citep[Theorem 4]{SF2022}, so for each $j\in\{1,2,\dots,J\}$
\[
\big|\cP_j(\bv)-\cP_j(\bv')\big|\leqslant\Prob\big(\beps\in(C^j_\bv\setminus C^j_{\bv'})\cup(C^j_{\bv'}\setminus C^j_\bv)\big)\leqslant\Prob(\cA(\bv+\beps)\neq\cA(\bv'+\beps)),
\]
with Item~\ref{B3i1} of Proposition~\ref{prop:B3} then giving the desired implication. Conversely, assume that $\cP$ is single-valued and locally Lipschitz continuous, and let $\cK\subseteq\R^J$ be compact.\\
Then, for each $\bv,\bv'\in\cK$, we have the set containment
\[
\{\bt\in\R^J;\ \cA(\bv+\bt)\cap\cA(\bv'+\bt)=\emptyset\}\subseteq\bigcup_{j=1}^J\Big(C^j_{\bv+2\bu_j\cdot\|\bv-\bv'\|}\setminus C^j_{\bv-2\bu_j\cdot\|\bv-\bv'\|}\Big),
\]
with the probability of the right-hand side upper bounded by
\[
\sum_{j=1}^J\Big(\cP_j(\bv+2\bu_j\cdot\|\bv-\bv'\|)-\cP_j(\bv-2\bu_j\cdot\|\bv-\bv'\|)\Big)\leqslant4\sigma J\cdot\|\bv-\bv'\|,
\]
with $\sigma=\sigma(\cK')$ the Lipschitz constant tied to the compact set
\[
\cK':=\{\bx\pm2\bu_j\cdot\|\bx-\by\|;\ \bx,\by\in\cK,\ j\geqslant1\}.
\]
Condition \Cp{} is thus equivalent to everywhere single-valuedness and local Lipschitz continuity of $\cP$, which is Item~\ref{wdz1}.

\textbf{Step 2:} As $\cP=\partial W$, $\cP$ is single-valued if and only if $W$ is differentiable, in which case $\cP=\nabla W$ \citep[Theorem 25.1]{Rockafellar1970}. Hence Items~\ref{wdz1} and~\ref{wdz3} are equivalent.

\textbf{Step 3:} We show that Items~\ref{wdz2}, \ref{wdz3} and~\ref{wdz4} are equivalent. The argument follows \citet[Theorem 4.1, (a) $\implies$ (d) $\implies$ (c) $\implies$ (b)]{GoebelRockafellar2008} with $f=W$; their condition (d) is equivalent to Definition~\ref{def:alsc}.\footnote{Given a compact $\cS\subseteq\graph\partial W^*$, take their $K$ and $K'$ to be the projections of $\cS$. Conversely, given their $K$ and $K'$, take $\cS:=\graph\partial W^*\cap(K\times K')$, which is compact as $\graph\partial W^*$ is closed.} Recall that $\cP^{-1}=\partial W^*$ \citep[Theorem 2]{SF2022}, so that $\graph\cP^{-1}=\graph\partial W^*$.

Assume Item~\ref{wdz3}, and let $\cS\subseteq\graph\partial W^*$ be compact. Each $(\bq,\bv)\in\cS$ has $\bq=\nabla W(\bv)$. Let $V:=\{\bv;\ (\bq,\bv)\in\cS\}$ and $U:=V+B(\bzero,\sqrt2)$, both compact, and let $L\geqslant1$ be a Lipschitz constant of $\nabla W$ on $U$. Fix $(\bq,\bv)\in\cS$ and $\bq'\in\Delta$, and put $\bz:=\bv+(\bq'-\bq)/L$. As $\|\bq'-\bq\|\leqslant\sqrt2$, the segment $[\bv,\bz]$ lies in $U$, so
\[
W(\bz)-W(\bv)-\langle\bq,\bz-\bv\rangle=\int_0^1\langle\nabla W(\bv+s(\bz-\bv))-\nabla W(\bv),\bz-\bv\rangle\dif s\leqslant\tfrac L2\|\bz-\bv\|^2.
\]
Since $\bq=\nabla W(\bv)$, the Fenchel--Young inequality $W(\bv)+W^*(\bq)\geqslant\langle\bq,\bv\rangle$ holds with equality \citep[Theorem 23.5]{Rockafellar1970}. Using this and the definition of $W^*$, it follows that
\begin{align*}
W^*(\bq')\geqslant\langle\bq',\bz\rangle-W(\bz)
&\geqslant W^*(\bq)+\langle\bv,\bq'-\bq\rangle+\langle\bq'-\bq,\bz-\bv\rangle-\tfrac L2\|\bz-\bv\|^2\\
&=W^*(\bq)+\langle\bv,\bq'-\bq\rangle+\tfrac1{2L}\|\bq'-\bq\|^2.
\end{align*}
For $\bq'\notin\Delta$ the inequality holds trivially, as $W^*(\bq')=+\infty$ \citep[Theorem 2]{SF2022}. This is Item~\ref{wdz4} with $\sigma=1/L$.

Assume Item~\ref{wdz4}. Adding the inequality of Definition~\ref{def:alsc} for $(\bq_1,\bv_1),(\bq_2,\bv_2)\in\cS$ to the one with the roles exchanged gives $\langle\bq_1-\bq_2,\bv_1-\bv_2\rangle\geqslant\sigma\|\bq_1-\bq_2\|^2$, which is Item~\ref{wdz2}.

Assume Item~\ref{wdz2}. If $\bq,\bq'\in\cP(\bv)$, applying Item~\ref{wdz2} to $\cS:=\{(\bq,\bv),(\bq',\bv)\}$ gives $0\geqslant\sigma\|\bq-\bq'\|^2$. So $\cP$ is single-valued, $\cP=\nabla W$, and $\nabla W$ is continuous \citep[Theorem 25.5]{Rockafellar1970}. For compact $\cK\subseteq\R^J$, $\cS:=\{(\nabla W(\bv),\bv);\ \bv\in\cK\}$ is compact, and Item~\ref{wdz2} with the Cauchy--Schwarz inequality gives $\|\nabla W(\bv)-\nabla W(\bv')\|\leqslant\sigma^{-1}\|\bv-\bv'\|$ for $\bv,\bv'\in\cK$. This is Item~\ref{wdz3}.

\textbf{Step 4:} The final equivalence between Items~\ref{wdz1} and~\ref{wdz5} follows from the fact that Hausdorff continuity implies single-valuedness of $\cP$ (Proposition~\ref{prop:B1}), and that the Hausdorff and Euclidean distances coincide whenever $\cP$ is single-valued.
\end{proofof}

\begin{proofof}{Theorem~\ref{thm:HM}}
We set up for an application of \citet{GoebelRockafellar2008}, taking their $f=W^*$ such that their $f^*=W$, using that $W^*$ is a proper, lower semicontinuous and convex function by \citet[Theorem 2]{SF2022}.\\
The proof is organized as follows: Step 1 proves that Item~\ref{hm1} implies Condition \Sp, Step 2 proves that Condition \Sp{} implies Item~\ref{hm1}, Step 3 proves the equivalence of Items~\ref{hm1} through~\ref{hm4}, and Step 4 proves the equivalence of Items~\ref{hm2} and~\ref{hm5}.

\textbf{Step 1:} We first establish that local strong monotonicity of $\cP$ (Item~\ref{hm1}) implies Condition \Sp. Assume that each compact subset $\cS\subseteq\graph\cP$ admits a $\sigma=\sigma(\cS)\in(0,\infty)$ such that
\[
(\bx_1,\by_1),(\bx_2,\by_2)\in\cS\implies\langle\bx_1-\bx_2,\by_1-\by_2\rangle\geqslant\sigma\cdot\|\bx_1-\bx_2\|^2,
\]
which, as $\graph\cP$ is closed \citep[Theorem 17.11]{AliprantisBorder2006} and $\cP$ takes values in the bounded set $\Delta$, is equivalent to having for each compact $\cK'\subseteq\R^J$ a constant $\sigma'=\sigma'(\cK')\in(0,\infty)$ such that whenever $\bv,\bv'\in\cK'$ and $\by\in\cP(\bv)$, $\by'\in\cP(\bv')$
\begin{equation}\label{eq:B4}
\langle\bv-\bv',\by-\by'\rangle\geqslant\sigma'\cdot\|\bv-\bv'\|^2.
\end{equation}
Fix a compact $\cK'\subseteq\R^J$, $\bv,\bv'\in\cK'$ with $\bh:=\bv'-\bv$, and choice rules $\bxi$ and $\bxi'$ with $\by=\E[\bxi(\bv,\beps)]\in\cP(\bv)$ and $\by'=\E[\bxi'(\bv',\beps)]\in\cP(\bv')$. With $h_0:=0$, $\langle\bxi(\bv,\beps),\bh\rangle$ is almost surely a convex combination of $\{h_j\}_{j\in\cA(\bv+\beps)}$, and $\langle\bxi'(\bv',\beps),\bh\rangle$ a convex combination of $\{h_j\}_{j\in\cA(\bv'+\beps)}$. If $j,k\in\cA(\bv+\bt)=\cA(\bv'+\bt)$, then $j$ and $k$ tie at both $\bv+\bt$ and $\bv'+\bt$, so $h_j=h_k$. Hence $\langle\bxi'(\bv',\beps)-\bxi(\bv,\beps),\bh\rangle$ vanishes almost surely on $\{\cA(\bv+\beps)=\cA(\bv'+\beps)\}$, and it is at most $\max_{j\in\cJ}h_j-\min_{j\in\cJ}h_j\leqslant2\|\bh\|_\infty$ elsewhere. Together with \eqref{eq:B4},
\[
\sigma'\|\bh\|^2\leqslant\langle\by'-\by,\bh\rangle\leqslant2\|\bh\|_\infty\,\Prob(\cA(\bv+\beps)\neq\cA(\bv'+\beps))\leqslant2\|\bh\|\,\Prob(\cA(\bv+\beps)\neq\cA(\bv'+\beps)),
\]
so $\Prob(\cA(\bv+\beps)\neq\cA(\bv'+\beps))\geqslant\frac{\sigma'}2\|\bv-\bv'\|$. By Item~\ref{B3i2} of Proposition~\ref{prop:B3}, Condition \Sp{} holds.

\textbf{Step 2:} To conclude the converse, assume Condition \Sp, and let a compact $\cK\subseteq\R^J$ be given. Put $R:=\max_{\bv\in\cK}\|\bv\|_\infty$ and $\widetilde\cK:=\{\bx\in\R^J;\ \|\bx\|_\infty\leqslant3R\}$, and let $\sigma=\sigma(\widetilde\cK)\in(0,\infty)$ be the constant granted by Condition \Sp{} on $\widetilde\cK$. Fix $\bv,\bv'\in\cK$ with $\bh:=\bv'-\bv\neq\bzero$, $\by\in\cP(\bv)$ and $\by'\in\cP(\bv')$, and let $c_1<\dots<c_m$ and $\bv^{(1)},\dots,\bv^{(m)}$ be as in Item~\ref{fl3} of Lemma~\ref{lem:flow}. Since $\|\bv^{(k)}\|_\infty\leqslant\|\bv\|_\infty+\|\bh\|_\infty\leqslant3R$, every $\bv^{(k)}$ lies in $\widetilde\cK$. Items~\ref{fl2} and~\ref{fl3} of Lemma~\ref{lem:flow} then give
\begin{align*}
\langle\bv'-\bv,\by'-\by\rangle
&\geqslant\sum_{k=1}^{m-1}(c_{k+1}-c_k)\,\Prob\big(\cA(\bv^{(k)}+\beps)\cap\cA(\bv^{(k+1)}+\beps)=\emptyset\big)\\
&\geqslant\sigma\sum_{k=1}^{m-1}(c_{k+1}-c_k)\,\|\bv^{(k+1)}-\bv^{(k)}\|
\geqslant\sigma\sum_{k=1}^{m-1}(c_{k+1}-c_k)^2\\
&\geqslant\frac{\sigma}{J}(c_m-c_1)^2
\geqslant\frac{\sigma}{J^2}\|\bv'-\bv\|^2.
\end{align*}
The fourth inequality is the Cauchy--Schwarz inequality over the $m-1\leqslant J$ terms. The last uses $c_m-c_1\geqslant\|\bh\|_\infty$, as $h_0=0$ is among the values $c_k$, and $\|\bh\|^2\leqslant J\|\bh\|_\infty^2$. This is \eqref{eq:B4} with $\sigma'=\sigma(\widetilde\cK)/J^2$, so Condition \Sp{} implies Item~\ref{hm1}.

\textbf{Step 3:} With $f=W^*$, we have $\partial f=\cP^{-1}$ and $\partial f^*=\cP$ \citep[Theorems 1 and 2]{SF2022}, and conditions (a)--(c) of \citet[Theorem 4.1]{GoebelRockafellar2008} are Items~\ref{hm4}, \ref{hm2} and~\ref{hm1}, respectively. For (a), their essential differentiability coincides with almost differentiability for the closed function $W^*$ \citep[Theorem 26.1]{Rockafellar1970}, and $\inte\dom W^*=\inte\Delta$, as $\inte\Delta\subseteq\dom\partial W^*\subseteq\dom W^*\subseteq\Delta$ \citep[Theorem 2]{SF2022}. For (b), single-valuedness of $\cP^{-1}$ on its domain is equivalent to Condition \Sc{}, in which case $\dom\cP^{-1}=\inte\Delta$ is open and $\cP^{-1}=\nabla W^*$ is continuous there (\citealp[Theorem 5]{SF2022}; \citealp[Theorem 25.5]{Rockafellar1970}). Local Lipschitz continuity relative to the graph, as in (b), and on compact subsets of the domain, as in Item~\ref{hm2}, therefore coincide. Finally, \citet[Corollary 4.3]{GoebelRockafellar2008} gives the equivalence of (a) and Item~\ref{hm3}: their condition $(\diamond)$ holds with $K'=\Delta$, as $\partial W=\cP$ takes values in $\Delta$, and $\dom\partial W=\R^J$ is convex \citep[Theorems 1 and 2]{SF2022}. Their essential local strong convexity of the finite function $W$ is local strong convexity in the sense of Section~\ref{sec:defs}. Hence Items~\ref{hm1} through~\ref{hm4} are equivalent. As Condition \Sp{} immediately implies Condition \Sc{}, the comments on domains and ranges follow from \citet[Theorem 5]{SF2022}.

\textbf{Step 4:} We now address the remaining equivalence between Items~\ref{hm2} and~\ref{hm5}. Item~\ref{hm5} implies that $\cP(\bv)$ and $\cP(\bv')$ are disjoint for $\bv\neq\bv'$, so $\cP^{-1}$ is single-valued, with $\dom\cP^{-1}=\range\cP=\inte\Delta$ \citep[Theorem 5]{SF2022}. In particular, any compact $\cQ\subseteq\dom\cP^{-1}$ has $\cK=\cP^{-1}(\cQ)$ compact in $\R^J$ by \citet[Theorem 24.7]{Rockafellar1970}. Item~\ref{hm5} then provides a constant $\sigma=\sigma(\cK)\in(0,\infty)$ for which $\bp,\bp'\in\cQ$ satisfy
\[
\|\cP^{-1}(\bp)-\cP^{-1}(\bp')\|\leqslant\frac1\sigma\cdot d\big(\cP(\cP^{-1}(\bp)),\cP(\cP^{-1}(\bp'))\big)\leqslant\frac1\sigma\cdot\|\bp-\bp'\|,
\]
establishing local Lipschitz continuity of $\cP^{-1}$. Conversely, let $\cK\subseteq\R^J$ be compact. Then $\cQ:=\cP(\cK)=\partial W(\cK)$ is compact \citep[Theorem 24.7]{Rockafellar1970}, and $\cQ\subseteq\range\cP=\inte\Delta$ \citep[Theorem 5]{SF2022}, so the Lipschitz condition holds on $\cQ$ with some constant $\frac1\sigma$. It follows for $\bv,\bv'\in\cK$ and $\bp\in\cP(\bv)$, $\bp'\in\cP(\bv')$ that
\[
\|\bv-\bv'\|=\|\cP^{-1}(\bp)-\cP^{-1}(\bp')\|\leqslant\frac1\sigma\cdot\|\bp-\bp'\|.
\]
By passing to the minimum, we find
\[
\|\bv-\bv'\|\leqslant\frac1\sigma\cdot\min_{\bp\in\cP(\bv),\bp'\in\cP(\bv')}\|\bp-\bp'\|=\frac1\sigma\cdot d(\cP(\bv),\cP(\bv')),
\]
concluding the proof.
\end{proofof}

\begin{proofof}{Proposition~\ref{prop:Cplus}}
Item~\ref{cp1}. As the utility differences are absolutely continuous, utility ties have probability zero (Section~\ref{sec:first}). So Condition \Cc{} holds, and $\cP_j(\bv)=\Prob(\beps\in C^j_\bv)$ \citep[Theorem 4]{SF2022}. Let $M\in(0,\infty)$ bound the densities of the utility differences. Fix $\bv,\bh\in\R^J$ and $j\geqslant1$. If $\bt$ lies in exactly one of $C^j_\bv$ and $C^j_{\bv+\bh}$, one of the defining inequalities holds at one of $\bv$ and $\bv+\bh$ but not at the other. So either $t_j$ lies in an interval of length $|h_j|$, or $t_j-t_i$ lies in an interval of length $|h_i-h_j|\leqslant2\|\bh\|_\infty$ for some $i\geqslant1$, $i\neq j$. Hence
\[
\big|\cP_j(\bv+\bh)-\cP_j(\bv)\big|\leqslant\Prob\big(\beps\in(C^j_{\bv+\bh}\setminus C^j_\bv)\cup(C^j_\bv\setminus C^j_{\bv+\bh})\big)\leqslant2JM\|\bh\|_\infty
\]
for all $\bv,\bh\in\R^J$, so $\cP$ is globally Lipschitz continuous, and Condition \Cp{} holds by Theorem~\ref{thm:WDZ}.

Item~\ref{cp2}. By assumption, there is a constant $K\in(0,\infty)$ with $f_\beps(\bt)\leqslant K(1+\|\bt\|)^{-a}$ for all $\bt\in\R^J$. Let $\bd\in\R^J$ with $\|\bd\|=1$, and write $\bt=r\bd+\by$ with $r\in\R$ and $\by$ in the orthogonal complement $\bd^\perp$ of $\bd$, which is an orthogonal change of coordinates. By Fubini's theorem, $\langle\bd,\beps\rangle$ has the density $r\mapsto\int_{\bd^\perp}f_\beps(r\bd+\by)\dif\by$, the integral of $f_\beps$ over the hyperplane $\{\bt;\ \langle\bd,\bt\rangle=r\}$. As $\|r\bd+\by\|\geqslant\|\by\|$, this density is at most $KM'$, where $M':=\int_{\R^{J-1}}(1+\|\by\|)^{-a}\dif \by<\infty$ as $a>J-1$ (with $M':=1$ for $J=1$). Taking $\bd=\bu_j$ and $\bd=(\bu_j-\bu_i)/\sqrt2$ shows that the utility differences have bounded densities, and Item~\ref{cp1} applies.

\end{proofof}

\begin{proofof}{Proposition~\ref{prop:Splus}}
Let a compact $\cK\subseteq\R^J$ be given, and choose $R_0\in(0,\infty)$ with $\cK\subseteq B(\bzero,R_0)$. For $\bv,\bv'\in\cK$, pick $j_0\in\{1,2,\dots,J\}$ for which $|v_{j_0}-v'_{j_0}|\geqslant\frac{\|\bv-\bv'\|}{\sqrt J}$, and let
\begin{align*}
E:=\Big\{\bt;\ &t_{j_0}\in\big(-\max\{v_{j_0},v'_{j_0}\},-\min\{v_{j_0},v'_{j_0}\}\big),\\
&t_i\in\big(-\max\{v_i,v'_i\}-1,-\max\{v_i,v'_i\}\big)\text{ for }i\neq j_0\Big\}.
\end{align*}
For $\bt\in E$, every alternative $i\notin\{0,j_0\}$ has negative utility at both $\bv$ and $\bv'$, while alternative $j_0$ has positive utility at one of them and negative utility at the other. Hence one of $\cA(\bv+\bt)$ and $\cA(\bv'+\bt)$ equals $\{j_0\}$ and the other equals $\{0\}$. With $R:=\sqrt J(R_0+1)$, so that $E\subseteq B(\bzero,R)$,
\begin{align*}
\Prob\big(\cA(\bv+\beps)\cap\cA(\bv'+\beps)=\emptyset\big)\geqslant\int_Ef_\beps(\bt)\dif\lambda(\bt)
&\geqslant\inf_{\bt\in B(\bzero,R)}f_\beps(\bt)\cdot\lambda(E)\\
&\geqslant\inf_{\bt\in B(\bzero,R)}f_\beps(\bt)\cdot\frac{\|\bv-\bv'\|}{\sqrt J},
\end{align*}
since $\lambda(E)=|v_{j_0}-v'_{j_0}|$. As $f_\beps$ is locally bounded away from zero, this is Condition \Sp{} on $\cK$ with $\sigma=\sigma(\cK)=\inf_{\bt\in B(\bzero,R)}f_\beps(\bt)\cdot\frac1{\sqrt J}$, completing the proof.
\end{proofof}

\begin{proofof}{Theorem~\ref{thm:both}}
The equivalence of Items~\ref{both1} through~\ref{both4} follows from the corresponding items of Theorems~\ref{thm:WDZ} and~\ref{thm:HM}. The final Item~\ref{both5} follows by combining Item~\ref{wdz5} of Theorem~\ref{thm:WDZ} with Item~\ref{hm5} of Theorem~\ref{thm:HM} and noting that the Euclidean and the Hausdorff distances coincide when $\cP$ is single-valued. Single-valuedness of $\cP$, in turn, follows from its Hausdorff continuity by Proposition~\ref{prop:B1}.
\end{proofof}

\clearpage
\section{Examples}\label{app:examples}

\begin{example}[\Cc{} but not \Cp]\label{ex:1}
Let $J=1$ and let $\varepsilon$ have density $f_\beps(x)=(2\sqrt x)^{-1}$ for $x\in(0,1)$. Then $\cP(v)=1-F_\beps(-v)$ has derivative $f_\beps(-v)$, which diverges as $v\uparrow0$, so local Lipschitz continuity fails at $v=0$. As $F_\beps$ is absolutely continuous, the distribution satisfies Condition \Cc{}.
\end{example}

\begin{example}[\Sc{} but not \Sp]\label{ex:2}
Let $\Phi,\varphi$ denote, respectively, the CDF and the density of the standard normal distribution in $\R$, and let $g(x):=ax^{a-1}$, $x\in[0,1]$, denote the density of the beta distribution with shape parameters $a>1$ and $1$. Consider a one-dimensional random variable $\varepsilon$ whose density is given by
\[
f_\beps(x)=\begin{cases}g(x)\cdot(\Phi(1)-\Phi(0)) & x\in[0,1]\\ \varphi(x) & x\notin[0,1].\end{cases}
\]
Then, $F_\beps$ is absolutely continuous and strictly increasing. Still, it holds that $\cP(0)-\cP(-y)=F_\beps(y)-F_\beps(0)=(\Phi(1)-\Phi(0))\cdot y^a$ for every $y\in[0,1]$. This shows that $\cP$ is not locally strongly monotone, so Condition \Sp{} fails (Theorem~\ref{thm:HM}). However, as the distribution of $\varepsilon$ has full support, it satisfies Condition \Sc{}.
\end{example}

\begin{example}[\Cp{} but not \Sc]\label{ex:3}
Let $J=2$ and $\beps=(Z,-Z)$, where $Z$ is a real random variable with bounded density. Then $\beps$ has no density on $\R^2$, but the utility differences $Z$, $-Z$ and $2Z$ have bounded densities, so Condition \Cp{} holds by Item~\ref{cp1} of Proposition~\ref{prop:Cplus}. Condition \Sc{} fails, however. If $v_1+v_2>0$, then $\max\{v_1+Z,v_2-Z\}\geqslant(v_1+v_2)/2>0$, so the outside option is never optimal at $\bv$ or at $\bv+(\delta,\delta)$, $\delta>0$, while the utility difference between alternatives 1 and 2 is the same at both. Hence $\cA(\bv+\beps)=\cA(\bv+(\delta,\delta)+\beps)$ almost surely.
\end{example}

\begin{example}[\Sp{} but not \Cc]\label{ex:4}
Let $J=1$ and let the distribution of $\varepsilon$ be the equal mixture of the point mass at $0$ and $N(0,1)$. Then $\cP(0)=[\frac14,\frac34]$ and $\cP^{-1}(q)=\{0\}$ for $q\in[\frac14,\frac34]$, so demand is set-valued and $W$ has a kink at $0$. Still, $\Prob(a<\varepsilon<b)\geqslant\frac12(\Phi(b)-\Phi(a))$, so Condition \Sp{} holds, and by Theorem~\ref{thm:HM}, $\cP^{-1}$ is single-valued and locally Lipschitz continuous on $(0,1)$.
\end{example}

\begin{example}[Heavy tails]\label{ex:5}
Let $\varepsilon_1,\dots,\varepsilon_J$ be i.i.d.\ standard Cauchy. Each utility difference is Cauchy, with bounded density, and $\beps$ has a continuous and strictly positive density. By Propositions~\ref{prop:Cplus} and~\ref{prop:Splus}, Conditions \Cp{} and \Sp{} hold, and $\cP$ is globally Lipschitz, although $\E[|\varepsilon_j|]=+\infty$. 
\end{example}

\section*{Declaration of generative AI and AI-assisted technologies in the manuscript preparation process}
During the preparation of this work, the authors used AI tools to check the manuscript for errors and to generate an AI review report. After using these tools, the authors reviewed and edited the content as needed and take full responsibility for the content of the published article.


\clearpage
\begin{thebibliography}{99}
\setlength{\itemsep}{0.45em}

\bibitem[Aliprantis and Border(2006)]{AliprantisBorder2006}
\textsc{Aliprantis, C.~D. and K.~C. Border} (2006): \emph{Infinite Dimensional Analysis: A Hitchhiker's Guide}, 3rd ed., Berlin: Springer.

\bibitem[Beresteanu et~al.(2011)Beresteanu, Molchanov, and Molinari]{BMM2011}
\textsc{Beresteanu, A., I.~Molchanov, and F.~Molinari} (2011): ``Sharp Identification Regions in Models with Convex Moment Predictions,'' \emph{Econometrica}, 79, 1785--1821.

\bibitem[Berry et~al.(1995)Berry, Levinsohn, and Pakes]{BLP1995}
\textsc{Berry, S., J.~Levinsohn, and A.~Pakes} (1995): ``Automobile Prices in Market Equilibrium,'' \emph{Econometrica}, 63, 841--890.

\bibitem[Blondel et~al.(2020)Blondel, Martins, and Niculae]{Blondel2020}
\textsc{Blondel, M., A.~F.~T. Martins, and V.~Niculae} (2020): ``Learning with Fenchel--Young Losses,'' \emph{Journal of Machine Learning Research}, 21, 1--69.

\bibitem[Daly and Zachary(1978)]{DalyZachary1978}
\textsc{Daly, A. and S.~Zachary} (1978): ``Improved Multiple Choice Models,'' in \emph{Determinants of Travel Choice}, ed.\ by D.~A. Hensher and M.~Q. Dalvi, Farnborough: Saxon House, 335--357.

\bibitem[Goebel and Rockafellar(2008)]{GoebelRockafellar2008}
\textsc{Goebel, R. and R.~T. Rockafellar} (2008): ``Local Strong Convexity and Local Lipschitz Continuity of the Gradient of Convex Functions,'' \emph{Journal of Convex Analysis}, 15, 263--270.

\bibitem[Hotz and Miller(1993)]{HotzMiller1993}
\textsc{Hotz, V.~J. and R.~A. Miller} (1993): ``Conditional Choice Probabilities and the Estimation of Dynamic Models,'' \emph{Review of Economic Studies}, 60, 497--529.

\bibitem[Kaido and Molinari(2025)]{KaidoMolinari2025}
\textsc{Kaido, H. and F.~Molinari} (2025): ``Information Based Inference in Models with Set-Valued Predictions and Misspecification,'' Working paper.

\bibitem[Kallenberg(2002)]{Kallenberg2002}
\textsc{Kallenberg, O.} (2002): \emph{Foundations of Modern Probability}, 2nd ed., New York: Springer.

\bibitem[Lin et~al.(2026)Lin, Yin, and Liu]{LinYinLiu2026}
\textsc{Lin, X., Y.~Yin, and T.~Liu} (2026): ``Fenchel--Young Estimators of Perturbed Utility Models,'' \emph{Working paper, arXiv:2602.21376v3}.

\bibitem[McFadden(1978)]{McFadden1978}
\textsc{McFadden, D.} (1978): ``Modeling the Choice of Residential Location,'' \emph{Transportation Research Record}, 673, 72--77.

\bibitem[McFadden(1981)]{McFadden1981}
\rule{3em}{0.4pt}\ (1981): ``Econometric Models of Probabilistic Choice,'' in \emph{Structural Analysis of Discrete Data with Econometric Applications}, ed.\ by C.~F. Manski and D.~McFadden, Cambridge, MA: MIT Press, 198--272.

\bibitem[Melo(2025)]{Melo2025}
\textsc{Melo, E.} (2025):
``Learning in Random Utility Models via Online Decision Problems,''
\emph{International Journal of Economic Theory}, 21(4), 494--526.

\bibitem[M{\"u}ller et~al.(2022)M{\"u}ller, Nesterov, and Shikhman]{MNS2022}
\textsc{M{\"u}ller, D., Y.~Nesterov, and V.~Shikhman} (2022):
``Discrete Choice Prox-Functions on the Simplex,''
\emph{Mathematics of Operations Research}, 47(1), 485--507.

\bibitem[Nevo(2001)]{Nevo2001}
\textsc{Nevo, A.} (2001): ``Measuring Market Power in the Ready-to-Eat Cereal Industry,'' \emph{Econometrica}, 69, 307--342.

\bibitem[Rockafellar(1970)]{Rockafellar1970}
\textsc{Rockafellar, R.~T.} (1970): \emph{Convex Analysis}, Princeton Mathematical Series 28, Princeton: Princeton University Press.

\bibitem[Rockafellar and Wets(2009)]{RockafellarWets2009}
\textsc{Rockafellar, R.~T. and R.~J.-B. Wets} (2009): \emph{Variational Analysis}, Grundlehren der mathematischen Wissenschaften 317, Berlin: Springer.

\bibitem[Rust(1994)]{Rust1994}
\textsc{Rust, J.} (1994): ``Structural Estimation of Markov Decision Processes,'' in \emph{Handbook of Econometrics}, Vol.~4, ed.\ by R.~F. Engle and D.~L. McFadden, Amsterdam: North-Holland, 3081--3143.

\bibitem[S{\o}rensen and Fosgerau(2022)]{SF2022}
\textsc{S{\o}rensen, J.~R.-V. and M.~Fosgerau} (2022): ``How McFadden Met Rockafellar and Learned to Do More with Less,'' \emph{Journal of Mathematical Economics}, 100, 102629.

\bibitem[Williams(1977)]{Williams1977}
\textsc{Williams, H.~C.} (1977): ``On the Formation of Travel Demand Models and Economic Evaluation Measures of User Benefit,'' \emph{Environment and Planning A}, 9, 285--344.

\end{thebibliography}
\end{document}